\documentclass[11pt]{article}
\usepackage[margin=1in]{geometry}
\usepackage{amsmath,amssymb,amsthm}
\usepackage{graphicx,booktabs}
\usepackage[round]{natbib}
\usepackage[colorlinks=true,linkcolor=blue,citecolor=blue,urlcolor=blue]{hyperref}
\usepackage{placeins}
\usepackage{float}

\newtheorem{theorem}{Theorem}
\newtheorem{lemma}{Lemma}
\newtheorem{proposition}{Proposition}
\newtheorem{corollary}{Corollary}
\theoremstyle{definition}

\newtheorem{assumption}{Assumption}

\title{Bias-Corrected Maximum-Likelihood Estimation\\ of Intrinsic Dimension}

\author{Ankur Dutta$^{1}$,\quad
Rituparna Dey$^{1}$,\quad Davit Sargsyan$^{2}$\quad and\quad Javier Cabrera$^{1}$\\[6pt]
{\small $^{1}$Department of Statistics, Rutgers University, Piscataway, New Jersey, U.S.A.}\\
{\small $^{2}$Johnson \& Johnson, New Brunswick, New Jersey, U.S.A.}}

\date{\today}

\begin{document}
\maketitle

\begin{abstract}
Maximum-likelihood estimators of intrinsic dimension based on distances to near neighbours, introduced by Cabrera (1993) for a ball of fixed radius and by Levina and Bickel (2004) for a fixed number of neighbours, are widely used but tend to underestimate the dimension when it is moderate or large. We study this bias for the fixed-radius estimator. For a smooth density $f$ on a flat $d$-dimensional support we show that, as the sample size grows, the estimator at a point $P$ with radius $\epsilon$ converges to $d+\beta(P)\,\epsilon^2+O(\epsilon^4)$, where $\beta(P)=d\,\Delta f(P)/\{(d+2)^2 f(P)\}$ and $\Delta$ is the Laplacian. The coefficient $\beta$ averages to zero over the whole distribution, but weighting the points by their number of neighbours makes the average negative for every smooth density, and so does leaving out the sparsest points of a Gaussian sample. On a curved support the expansion keeps its form, and $\beta$ gains a term from the second fundamental form that does not average to zero. Since the leading term is a multiple of $\epsilon^2$ and there are no odd powers, it can be removed by computing the averaged estimate at several radii and extrapolating a least-squares line in $\epsilon^2$ to $\epsilon=0$. The resulting estimator reduces the asymptotic bias from order $\epsilon^2$ to order $\epsilon^4$ and is invariant to the scale of the data. In simulations on ten settings it has the smallest average relative error among thirteen maximum-likelihood estimators and is among the five best in every setting, although it is less effective when the support has a boundary. An example with images of handwritten digits from the MNIST database illustrates the method on real data.
\end{abstract}


\section{Introduction}
\label{sec:intro}

\begin{figure}[H]
\centering
\includegraphics[width=0.9\textwidth]{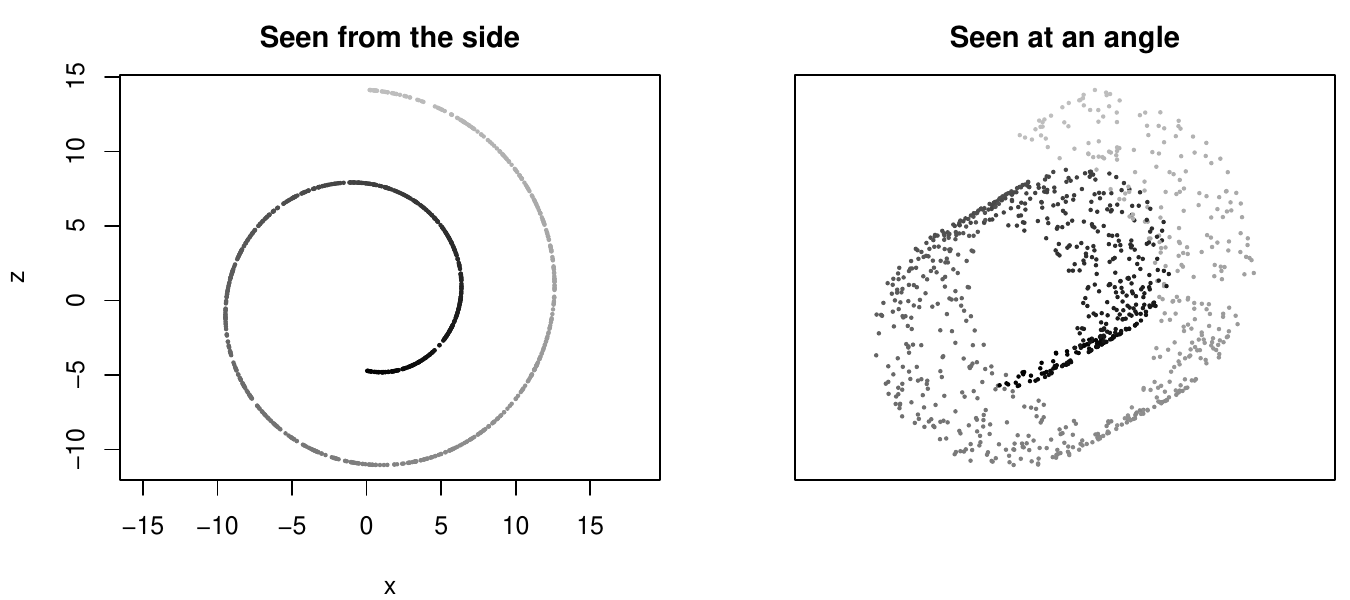}
\caption{A Swiss roll: $1000$ points in three coordinates that lie on a sheet of dimension two, seen from the side and at an angle. The shading runs along the roll.}
\label{fig:swiss}
\end{figure}

Data recorded in many variables often lie on or near a set of much lower dimension, and the number of variables needed to describe that set is the intrinsic dimension of the data. Figure~\ref{fig:swiss} shows a standard example, the Swiss roll: the points are recorded in three coordinates, but they lie on a rolled sheet, and two numbers are enough to locate a point on it. A similar example was used by \citet{cabrera1993projection}, who proposed a projection pursuit index based on the dimension estimate of \citet{cabrera1993applications} and applied it to a Swiss roll to identify its structure. Most methods of dimension reduction need the intrinsic dimension as an input: the number of principal components, or the dimension of the embedding in Isomap \citep{tenenbaum2000global}, locally linear embedding \citep{roweis2000nonlinear}, t-SNE \citep{vandermaaten2008visualizing} and UMAP \citep{mcinnes2018umap}. Many estimators have been proposed, and there is no consensus on which should be used \citep{camastra2016intrinsic}.

A large family of estimators uses the distances between neighbouring points. If the data have a density on a set of dimension $d$, the probability of a ball of small radius $r$ is proportional to $r^{d}$. \citet{grassberger1983measuring} estimate $d$ from the slope of the proportion of close pairs against the radius on a logarithmic scale. \citet{cabrera1993applications} treats the distances from a point to its neighbours within a fixed radius as a sample from the power law and obtains the maximum-likelihood estimator of $d$ in closed form. \citet{levina2004maximum} derive the corresponding estimator for a fixed number of neighbours, and later maximum-likelihood estimators include those of \citet{mackay2005comments}, \citet{rozza2012novel} and \citet{amsaleg2022intrinsicdimensionalityestimationtight}; the two-nearest neighbour estimator of \citet{Facco_2017} also has a maximum-likelihood form.

These estimators assume that the density is constant inside the ball, which holds only in the limit as the radius goes to zero. The estimator of \citet{cabrera1993applications} is consistent in that limit: as the number of points goes to infinity, the radius of the ball is taken to zero, but in such a way that the number of points inside the ball still goes to infinity. With the radius fixed the estimator converges to a value that is not $d$, and for a sample of finite size the radius cannot be made small without leaving too few neighbours. A bias therefore remains, and it is most serious when $d$ is large. This paper studies that bias and removes its leading term.

Related ideas appear in the dimension literature. The second-order expansion of the ball probability has been used in a local Poisson regression \citep{hino2017ider}, and nearest-neighbour estimates have been extrapolated over the neighbourhood size \citep{pmlr-v101-gomtsyan19a} and over the sample size \citep{Capelli2026}. \citet{dinoia2026scale} avoid the bias by choosing the size of each neighbourhood so that the density is nearly constant in it. For kernel averages on a curved support, expansions that contain the density and the curvature were obtained by \citet{hein2005intrinsic} and \citet{hein2007graph}; Theorem~\ref{thm:curved} is the corresponding statement for the ball. To our knowledge none of these works gives an explicit formula for the bias of the maximum-likelihood estimator, or studies the effect of averaging over points. The estimator is also closely related to the Hill estimator \citep{hill1975simple} of extreme value theory, a field with wide applications (see, for example, the discussion in \citealp{10.1093/jrsssc/qlad052}), as noted by \citet{amsaleg2022intrinsicdimensionalityestimationtight}. There the bias at a single point and methods to reduce it are well studied \citep{deHaanPeng1998,gomes2000alternatives,caeiro2005direct}, but to our knowledge they have not been applied to intrinsic dimension. Here the exponent of the bias term is known, so the correction is linear, and the estimate is an average over points with different local densities, which is the main subject of this paper.

Other algorithms for estimating intrinsic dimension exist \citep{fukunaga1971algorithm,johnsson2015low,ceruti2014danco,albergante2019estimating}; see \citet{bac2021scikit} for a survey. Many of them are computationally more demanding, and we restrict ourselves to maximum-likelihood estimators, which are simple and cheap to compute.

The paper is organised as follows.
\begin{itemize}
\item In Section~\ref{sec:background} we recall the estimator and what is exact about it when the power law holds.
\item In Section~\ref{sec:bias} we give the bias of the estimator at a point in geometric form: it is of order $\epsilon^{2}$, with a coefficient proportional to $\Delta f(P)/f(P)$ (Theorem~\ref{thm:bias}).
\item In Section~\ref{sec:averaging} we show that this coefficient averages to zero when all points receive equal weight, and that the average becomes negative when points are weighted by their numbers of neighbours or, for a Gaussian density, when points with few neighbours are excluded.
\item In Section~\ref{sec:correction} we propose a correction that regresses the averaged estimate on $\epsilon^{2}$ over several radii and takes the intercept. It reduces the asymptotic bias to order $\epsilon^{4}$ and is invariant to the scale of the data (Theorem~\ref{thm:correction}).
\item In Section~\ref{sec:manifold} we extend these results to a curved manifold, where curvature adds a term of order $\epsilon^{2}$ that does not average to zero.
\item In Section~\ref{sec:numerical} we compare thirteen maximum-likelihood estimators on ten simulated settings. The corrected estimator has the smallest average relative error and is among the five best in every setting, although it is less effective when the support has a boundary.
\item In Section~\ref{sec:realdata} we give an example with handwritten digits from the MNIST database, and in Section~\ref{sec:discussion} we discuss the limitations and open questions.
\end{itemize}
The proofs are in the appendices.
\section{Background}
\label{sec:background}

\subsection{Setting and notation}

Let $X_1,\dots,X_n$ be independent observations with density $f$ on $\mathbb{R}^{d}$. If the data are recorded in $\mathbb{R}^{p}$ with $p>d$ and lie in a $d$-dimensional affine subspace, nothing changes: the estimators below use the data only through the distances $|X_i-X_j|$, and these are the same in the subspace as in $\mathbb{R}^{d}$. Curved supports, that is, non-linear manifolds, are treated in Section~\ref{sec:manifold}.

For a point $P$ and a radius $r>0$ write $B_r(P)$ for the closed ball of radius $r$ about $P$, and
\[
  N(P,r)=\int_{B_r(P)} f(x)\,dx
\]
for its probability. Let $V_d$ denote the volume of the unit ball. If $f$ is continuous and positive at $P$, then
\begin{equation}
  N(P,r)=C\,r^{d}\{1+o(1)\}\quad (r\to 0),\qquad C=f(P)\,V_d .
  \label{eq:powerlaw}
\end{equation}
Taking logarithms, $\log N(P,r)=\log C+d\log r+o(1)$. When $r$ goes to zero, $\log C/\log r$ goes to zero, so that $\log N(P,r)/\log r\to d$. The dimension therefore appears as the exponent with which the probability of a small ball grows, and it can be read at a single point. The estimator of \citet{grassberger1983measuring} uses the same exponent after averaging $N(P,r)$ over $P$.

\subsection{The maximum-likelihood estimator}

Fix a point $P$ and a radius $\epsilon$ with $0<N(P,\epsilon)<1$. Let $m$ be the number of independent observations in $B_\epsilon(P)$, and $R_1,\dots,R_m$ their distances from $P$. When $P$ is itself one of the observations, it is left out and the other $n-1$ are used.

\begin{lemma}
\label{lem:neighbours}
Conditionally on $m\ge 1$, the distances $R_1,\dots,R_m$ are independent with common distribution function
\[
  F(r)=\frac{N(P,r)}{N(P,\epsilon)},\qquad 0\le r\le\epsilon .
\]
\end{lemma}

The lemma needs no assumption on $f$. Conditioning on $m$ removes the level of the density, and what remains is the shape of $N(P,\cdot)$ on $[0,\epsilon]$.

\citet{cabrera1993applications} takes \eqref{eq:powerlaw} to hold exactly on the ball, $N(P,r)=C\,r^{d}$ for $0\le r\le\epsilon$. This is the case when the density is constant on the ball, so that the observations in it are uniformly distributed. Then $F(r)=(r/\epsilon)^{d}$, the constant $C$ cancels, and the variables
\[
  U_i=\log(\epsilon/R_i),\qquad i=1,\dots,m,
\]
are independent and exponentially distributed with rate $d$. The likelihood of $d$ is $d^{m}e^{-dS}$ with $S=\sum_{i}U_i$, and it is maximised at
\begin{equation}
  \hat d(P)=\frac{m}{S}
  =\biggl\{\frac1m\sum_{i=1}^{m}\log\frac{\epsilon}{R_i}\biggr\}^{-1}.
  \label{eq:mle}
\end{equation}
The estimator does not involve $f(P)$, and it does not change if the data and $\epsilon$ are multiplied by the same constant.

\begin{proposition}
\label{prop:gamma}
Suppose $N(P,r)=C\,r^{d}$ for $0\le r\le\epsilon$, as when the points are uniformly distributed in the ball. Conditionally on $m$, the sum $S$ has the gamma distribution with shape $m$ and rate $d$. Hence
\[
  E\Bigl(\frac{m}{S}\Bigr)=\frac{m}{m-1}\,d \quad (m\ge 2),
  \qquad
  E\Bigl(\frac{m-1}{S}\Bigr)=d,\quad
  \operatorname{var}\Bigl(\frac{m-1}{S}\Bigr)=\frac{d^{2}}{m-2}
  \quad (m\ge 3).
\]
\end{proposition}

So $m/S$ overestimates $d$ by the factor $m/(m-1)$, which is close to one for the numbers of neighbours used in practice, and
\begin{equation}
  \tilde d(P)=\frac{m-1}{S}
  \label{eq:unbiased}
\end{equation}
is exactly unbiased under the power law. Its variance is finite only for $m\ge 3$. We use $\tilde d(P)$ as the local estimate throughout, and we use it only at points with at least three neighbours.

\citet{levina2004maximum} fix the number of neighbours instead of the radius. If $T_k$ is the distance from $P$ to its $k$th nearest neighbour, then conditionally on $T_k$ the $k-1$ nearer distances are independent with distribution function $N(P,r)/N(P,T_k)$ on $[0,T_k]$. Their estimator is \eqref{eq:mle} with $\epsilon=T_k$ and $m=k-1$, and Proposition~\ref{prop:gamma} applies to it with these values. In the first form the radius is the same at every point and the number of neighbours varies; in the second it is the other way round.

In the extreme-value theory area, $S/m$ is the Hill estimator \citep{hill1975simple} of the tail index of $1/R$, a variable whose tail probability is $P(1/R>x)\propto x^{-d}$ under the power law.

\subsection{Combining the local estimates}

A single ball holds few points, so the local estimates are combined. For a radius $\epsilon$ let $m_j$ and $S_j$ be the count and the sum computed in $B_\epsilon(X_j)$, and let $J(\epsilon)=\{j:m_j\ge 3\}$. We study the equal-weight average
\begin{equation}
  \hat d(\epsilon)=\frac{1}{|J(\epsilon)|}\sum_{j\in J(\epsilon)}\frac{m_j-1}{S_j}.
  \label{eq:average}
\end{equation}
Other choices have been proposed. \citet{cabrera1993applications} averages $m_j/S_j$ after removing five per cent of the values from each tail. \citet{levina2004maximum} average over the points and then over a range of $k$. \citet{mackay2005comments} recommend the pooled form $\sum_j m_j/\sum_j S_j$, which weights each point by its number of neighbours. At a fixed radius this is the estimator of \citet{takens1985}. Section~\ref{sec:averaging} shows that these choices are not equivalent: they lead to different leading biases.

Everything exact in this section rests on the power law holding on the whole ball. For a ball of positive radius it holds only to first order, as \eqref{eq:powerlaw} shows. The next section finds the following term of $N(P,r)$ and what it does to $\hat d(P)$.
\section{Bias at a point}
\label{sec:bias}

\subsection{The probability of a small ball}

The power law \eqref{eq:powerlaw} is the first term of an expansion. To find the next one we need $f$ to be smooth near $P$.

\begin{assumption}
\label{ass:smooth}
There is $\epsilon_0>0$ such that $f$ has continuous partial derivatives up to order four on $B_{\epsilon_0}(P)$, all fourth-order partial derivatives
are bounded there by a constant $M_4$, and $f(P)>0$.
\end{assumption}

\begin{theorem}
\label{thm:ballmass}
Under Assumption~\ref{ass:smooth}, for $0<r\le\epsilon_0$,
\[
  N(P,r)=C\,r^{d}\bigl\{1+a(P)\,r^{2}+\rho(r)\bigr\},
  \qquad
  a(P)=\frac{\Delta f(P)}{2(d+2)\,f(P)},
\]
where $C=f(P)V_d$, $\Delta$ is the Laplacian, and
$|\rho(r)|\le K r^{4}$ with $K=M_4d^{3}/\{24(d+4)f(P)\}$.
\end{theorem}

The proof integrates the Taylor expansion of $f$ about $P$ over the ball. The terms of first and third order are odd functions of $x-P$ and integrate to zero, which is why no term in $r$ or $r^{3}$ appears. Of the second-order terms only the diagonal ones survive, and they give the Laplacian. An expansion of this form is used by \citet{hino2017ider}; we state it with its constants because the later results need them.

The sign of $a(P)$ is the sign of $\Delta f(P)$. Where the density has a peak, $\Delta f<0$ and the ball holds less probability than $C r^{d}$. In the tails $\Delta f>0$ and it holds more. For the standard Gaussian density, $\Delta f/f=|P|^{2}-d$, so $a(P)$ is negative inside the sphere $|P|^{2}=d$ and positive outside it.

\subsection{The limit of the estimator}

Let $R$ be the distance from $P$ of an observation in $B_\epsilon(P)$, with distribution function $F$ as in Lemma~\ref{lem:neighbours}, and let $U=\log(\epsilon/R)$. Define
\[
  d_\infty(P,\epsilon)=\frac{1}{E(U)},
  \qquad
  E(U)=\int_0^{\epsilon}\frac{F(r)}{r}\,dr .
\]
The expression for $E(U)$ follows from $E(U)=\int_0^\infty P(U>u)\,du$ and the substitution $r=\epsilon e^{-u}$. Under the power law it equals $1/d$.

\begin{theorem}
\label{thm:limit}
Let Assumption~\ref{ass:smooth} hold and let $\epsilon\le\epsilon_0$ be fixed. As $n\to\infty$, both $m/S$ and $(m-1)/S$ computed in $B_\epsilon(P)$ converge almost surely to $d_\infty(P,\epsilon)$.
\end{theorem}

The count $m$ and the sum $S$ are sums of independent and identically distributed terms, one for each observation, and the result follows from the strong law of large numbers applied to each. With the radius fixed the estimator therefore does not converge to $d$. It converges to $d_\infty(P,\epsilon)$, and the difference is its bias.

\subsection{The bias}

\begin{theorem}
\label{thm:bias}
Under Assumption~\ref{ass:smooth} there are constants $\epsilon_2>0$ and $K_2<\infty$, depending only on $d$, $f(P)$, $\Delta f(P)$, $M_4$ and $\epsilon_0$, such that for $0<\epsilon\le\epsilon_2$
\[
  d_\infty(P,\epsilon)=d+\beta(P)\,\epsilon^{2}+\lambda(P,\epsilon),
  \qquad
  \beta(P)=\frac{2d}{d+2}\,a(P)=\frac{d\,\Delta f(P)}{(d+2)^{2}f(P)},
\]
with $|\lambda(P,\epsilon)|\le K_2\,\epsilon^{4}$.
\end{theorem}

The steps are short. By Theorem~\ref{thm:ballmass},
$F(r)=(r/\epsilon)^{d}\{1+a(r^{2}-\epsilon^{2})+O(\epsilon^{4})\}$.
Integrating against $1/r$ gives
\[
  E(U)=\frac1d-\frac{2a\,\epsilon^{2}}{d(d+2)}+O(\epsilon^{4}),
\]
and inverting gives the theorem. The mechanism can be read from this expression. Where the density has a peak, $a<0$ and $E(U)>1/d$: the neighbours lie closer to $P$ than the power law predicts, because the density is higher at the centre of the ball than near its edge, and the estimate falls below $d$. In the tails the opposite happens.

Three features of the result are used later. The bias contains $\epsilon^{2}$ and $\epsilon^{4}$ but no odd power of $\epsilon$. Its coefficient has the sign of $\Delta f(P)$, so it is negative in dense regions and positive in sparse ones. And the constants depend on $P$ only through $f(P)$, $\Delta f(P)$, $M_4$ and $\epsilon_0$, which allows a bound that holds over a set of points at once.

Theorem~\ref{thm:bias} corresponds to a known result in extreme-value theory. The variable $1/R$ belongs to the class of \citet{hall1982simple}, with second-order parameter $-2/d$, and the bias of $S/m$ is the second-order bias of the Hill estimator \citep{deHaanPeng1998}. What the present form adds is that the exponent is known and that the coefficient is expressed through the density.

The theorem describes the limit $n\to\infty$ with $\epsilon$ fixed, in which the number of neighbours grows. For a finite number of neighbours $(m-1)/S$ is unbiased under the power law (Proposition~\ref{prop:gamma}), but under the true distribution $F$ its expectation differs from $d_\infty$ by a term that vanishes as $m$ grows. We do not derive that term.

\subsection{Example: the Gaussian density}

For the standard Gaussian density on $\mathbb{R}^{d}$,
\[
  \beta(P)=\frac{d\,(|P|^{2}-d)}{(d+2)^{2}} .
\]
Here $N(P,r)$ is a non-central chi-squared probability, so $d_\infty(P,\epsilon)$ can be computed exactly by numerical integration and compared with $d+\beta(P)\epsilon^{2}$. Table~\ref{tab:gauss} does this for $d=5$. At $\epsilon=0.5$ the two agree to within $0.02$. At $\epsilon=1$ the term of order $\epsilon^{4}$ is visible, most clearly in the tail.

\begin{table}[H]
\centering
\caption{Exact limit $d_\infty(P,\epsilon)$ of the estimator and its second-order approximation $d+\beta(P)\epsilon^{2}$, for the standard Gaussian density with $d=5$.}
\label{tab:gauss}
\begin{tabular}{llcccc}
\toprule
 & & $|P|^{2}=1$ & $|P|^{2}=5$ & $|P|^{2}=9$ & $|P|^{2}=16$ \\
\midrule
\multicolumn{2}{l}{$\beta(P)$} & $-0.408$ & $0$ & $0.408$ & $1.122$ \\
$\epsilon=0.5$ & exact & $4.899$ & $4.997$ & $5.094$ & $5.261$ \\
 & $d+\beta\epsilon^{2}$ & $4.898$ & $5.000$ & $5.102$ & $5.281$ \\
$\epsilon=1$ & exact & $4.606$ & $4.962$ & $5.301$ & $5.861$ \\
 & $d+\beta\epsilon^{2}$ & $4.592$ & $5.000$ & $5.408$ & $6.122$ \\
\bottomrule
\end{tabular}
\end{table}
\section{The averaged estimator}
\label{sec:averaging}

By Theorem~\ref{thm:bias} the local estimate at a point $P$ targets $d+\beta(P)\epsilon^{2}$ up to terms of order $\epsilon^{4}$. The bias of an average of local estimates is therefore governed, to leading order, by the average of $\beta$ over the points that enter it, with the weights they are given. This section works out that average for the usual ways of combining the local estimates.

\subsection{Equal weights}

\begin{proposition}
\label{prop:cancel}
Let $f$ be positive and twice continuously differentiable on
$\mathbb{R}^{d}$, with $\Delta f$ integrable and
$\sup_{|x|=R}|\nabla f(x)|\,R^{d-1}\to 0$ as $R\to\infty$. If $X$ has density
$f$, then $E\{\beta(X)\}=0$.
\end{proposition}

\begin{proof}
Since $\beta=c_d\,\Delta f/f$ with $c_d=d/(d+2)^{2}$,
\[
  E\{\beta(X)\}=c_d\int\frac{\Delta f(x)}{f(x)}\,f(x)\,dx
  =c_d\int\Delta f(x)\,dx .
\]
By the divergence theorem the integral of $\Delta f$ over the ball of radius $R$ equals the integral of the outward derivative of $f$ over its surface, which is at most $\sup_{|x|=R}|\nabla f|$ times the area $dV_dR^{d-1}$ and tends to zero.
\end{proof}

The negative bias in dense regions and the positive bias in sparse regions offset each other when every point has the same weight. For the Gaussian density this is the statement that $E|X|^{2}=d$.

The proposition concerns the coefficient of $\epsilon^{2}$. It does not by itself show that the average of $d_\infty(X,\epsilon)$ over all $X$ is within $O(\epsilon^{4})$ of $d$, because the remainder in Theorem~\ref{thm:bias} grows as $f(P)$ decreases and is not bounded over an unbounded support. On a set where the density is bounded below, the full statement holds.

\begin{assumption}
\label{ass:compact}
$A\subset\mathbb{R}^{d}$ is compact with $P(X\in A)>0$, $f$ has continuous partial derivatives up to order four on an open set containing $A$, and $f>0$ on $A$.
\end{assumption}

\begin{theorem}
\label{thm:avgbias}
Under Assumption~\ref{ass:compact} there are $\epsilon_3>0$ and $K_3<\infty$ such that, for $0<\epsilon\le\epsilon_3$,
\[
  D_A(\epsilon):=E\{d_\infty(X,\epsilon)\mid X\in A\}
  =d+\bar\beta_A\,\epsilon^{2}+\bar\lambda(\epsilon),
  \qquad
  \bar\beta_A=E\{\beta(X)\mid X\in A\},
\]
with $|\bar\lambda(\epsilon)|\le K_3\,\epsilon^{4}$.
\end{theorem}

The constants in Theorem~\ref{thm:bias} depend on $P$ only through $f(P)$, $\Delta f(P)$, the bound on the fourth derivatives and $\epsilon_0$, and these are bounded on a compact set where $f$ is positive. The theorem follows by taking the conditional expectation.

\subsection{Leaving out sparse points}

The average \eqref{eq:average} runs over the points with at least three neighbours. For a fixed radius and a growing sample every point eventually qualifies, so in the limit of Section~\ref{sec:bias} nothing is left out. In practice the radius is tied to the distance to a near neighbour, the number of neighbours stays between about ten and sixty, and the points in the sparsest regions fall below three. We represent this by an average over a set $A$ that omits the sparse regions. The set is a model of the rule, not a consequence of it.

\begin{proposition}
\label{prop:drop}
Let $f$ be the standard Gaussian density on $\mathbb{R}^{d}$ and $A=\{x:|x|^{2}\le t\}$ with $0<t<\infty$. Then $\bar\beta_A<0$.
\end{proposition}

\begin{proof}
Here $\beta(x)=c_d(|x|^{2}-d)$ and $Y=|X|^{2}$ has mean $d$. The mean of $Y$ is a weighted average of $E(Y\mid Y\le t)$ and $E(Y\mid Y>t)$, and the second exceeds $t$, which is at least the first. Hence $E(Y\mid Y\le t)<d$.
\end{proof}

The points that are left out are those where $\beta$ is positive. Without them the average of $\beta$ is negative, and the averaged estimate falls below $d$.

\subsection{Weighting by the number of neighbours}

The pooled estimator $\sum_j m_j/\sum_j S_j$ is the reciprocal of an average of the local means $S_j/m_j$ with weights $m_j$. The expected number of neighbours is proportional to the density, so dense regions, where $\beta$ is negative, receive more weight.

\begin{proposition}
\label{prop:pool}
Under the conditions of Proposition~\ref{prop:cancel}, and if in addition $\sup_{|x|=R}f(x)|\nabla f(x)|\,R^{d-1}\to 0$ and $f\,\Delta f$, $f^{2}$ and $|\nabla f|^{2}$ are integrable, the average of $\beta$ with weights proportional to $f$ is
\[
  \beta_{\mathrm{pool}}
  =\frac{E\{\beta(X)f(X)\}}{E\{f(X)\}}
  =-\frac{d}{(d+2)^{2}}\,
  \frac{\int|\nabla f(x)|^{2}\,dx}{\int f(x)^{2}\,dx}<0 .
\]
\end{proposition}

\begin{proof}
$E\{\beta(X)f(X)\}=c_d\int f\,\Delta f\,dx=-c_d\int|\nabla f|^{2}\,dx$ by Green's identity, the boundary term vanishing by the added condition, and $E\{f(X)\}=\int f^{2}\,dx$. The ratio is strictly negative because a density is not constant.
\end{proof}

To leading order the pooled estimator therefore has bias $\beta_{\mathrm{pool}}\,\epsilon^{2}$, which is negative for every smooth density. For the standard Gaussian density $\beta_{\mathrm{pool}}=-d^{2}/\{2(d+2)^{2}\}$. With $d=5$ this is $-0.255$, and in samples of size $2000$ the pooled estimator had bias $-0.25$, $-0.54$ and $-0.92$ at $\epsilon=1$, $1.5$ and $2$, against predicted values of $-0.26$, $-0.57$ and $-1.02$.

\subsection{Trimming}

Removing equal fractions of the local estimates from both tails, as in \citet{cabrera1993applications}, also lowers the average. Under the power law the local estimate $(m-1)/S$ has an inverse gamma distribution, which is skewed to the right, so a symmetric trimmed mean lies below the mean. We have no formula for the size of this effect. Table~\ref{tab:averaging} shows it by simulation, together with the other two ways of combining.

\begin{table}[H]
\centering
\caption{Bias of three ways of combining the local estimates $(m-1)/S$, for the standard Gaussian density with $n=1000$ and the radius set to the median distance to the tenth neighbour. Means over 40 samples, with standard deviations in parentheses.}
\label{tab:averaging}
\begin{tabular}{lccc}
\toprule
 & Equal weights & 5\% trimmed mean & Pooled \\
\midrule
$d=5$ & $-0.20$ $(0.11)$ & $-0.39$ $(0.07)$ & $-0.32$ $(0.06)$ \\
$d=10$ & $-1.36$ $(0.16)$ & $-1.72$ $(0.13)$ & $-1.88$ $(0.13)$ \\
\bottomrule
\end{tabular}
\end{table}

All three are biased downward, the equal-weight average least. A large part of its remaining bias is the effect described by Proposition~\ref{prop:drop}, with further contributions from terms of order $\epsilon^{4}$ and from the finite number of neighbours.

\subsection{Why a smaller radius does not help}

At a single point the radius can be chosen to balance the squared bias $\beta^{2}\epsilon^{4}$ against a variance of order $d^{2}/m$. The best radius is proportional to $n^{-1/(d+4)}$, and at that radius the squared bias is $d/4$ times the variance, so for $d>4$ the bias is the larger part of the error.

For the average the balance is different. The following argument is heuristic. Each local estimate has variance about $d^{2}/(m-2)$, and $n$ balls with $m$ points each contain about $n/m$ that do not overlap, so the variance of the average is roughly
\[
  \frac{d^{2}}{m-2}\cdot\frac{m}{n}=\frac{d^{2}}{n}\cdot\frac{m}{m-2},
\]
which changes by about a fifth as $m$ goes from $10$ to $60$. The variance of the average is thus nearly the same at every radius, while its squared bias grows as $\epsilon^{4}$. The smallest usable radius is then the best single choice, and Table~\ref{tab:averaging} shows the bias that remains there. This bias has to be removed by using its form, which is the subject of the next section.

\subsection{The limit of the average}

Theorem~\ref{thm:limit} gives the limit of each local estimate. It does not give the limit of their average, because the local estimates share observations and are dependent. For an average over the observations that fall in a fixed set, and at a fixed radius, the limit is the following.

\begin{proposition}
\label{prop:lln}
Let $A$ satisfy Assumption~\ref{ass:compact} and let $0<\epsilon\le\epsilon_3$ be fixed, with $\epsilon_3$ as in Theorem~\ref{thm:avgbias}. Write $n_A$ for the number of observations in $A$ and
\[
  \bar d_A(\epsilon)=\frac{1}{n_A}\sum_{j:\,X_j\in A}\frac{m_j-1}{S_j},
\]
where $m_j$ and $S_j$ are computed at $X_j$ from the other $n-1$ observations, and $\bar d_A(\epsilon)$ is given an arbitrary value when $n_A=0$ or some $S_j=0$. Then $\bar d_A(\epsilon)\to D_A(\epsilon)$ in probability as $n\to\infty$.
\end{proposition}

The proof is given in Appendix~\ref{app:flat}. The proposition holds the radius fixed, and its limit $D_A(\epsilon)$ is not $d$. For the average to converge to $d$ itself, two things are needed as $n\to\infty$. The radius must shrink, $\epsilon_n\to0$, so that the bias, which is of order $\epsilon_n^{2}$ by Theorem~\ref{thm:avgbias}, vanishes. And it must not shrink too fast: the number of observations in a ball is of order $n\epsilon_n^{d}$, and the local estimates settle down only if this number grows without bound. These are the usual conditions for methods based on near neighbours, in which the number of neighbours grows with $n$, but more slowly than $n$. We do not give a formal statement of this limit. For a sample of given size the radius is bounded away from zero and a bias remains. That bias is the subject of this paper, and the correction of the next section reduces it from order $\epsilon^{2}$ to order $\epsilon^{4}$ without changing these conditions.


\section{The correction}
\label{sec:correction}

\subsection{Definition}

\begin{figure}[H]
\centering
\includegraphics[width=0.7\textwidth]{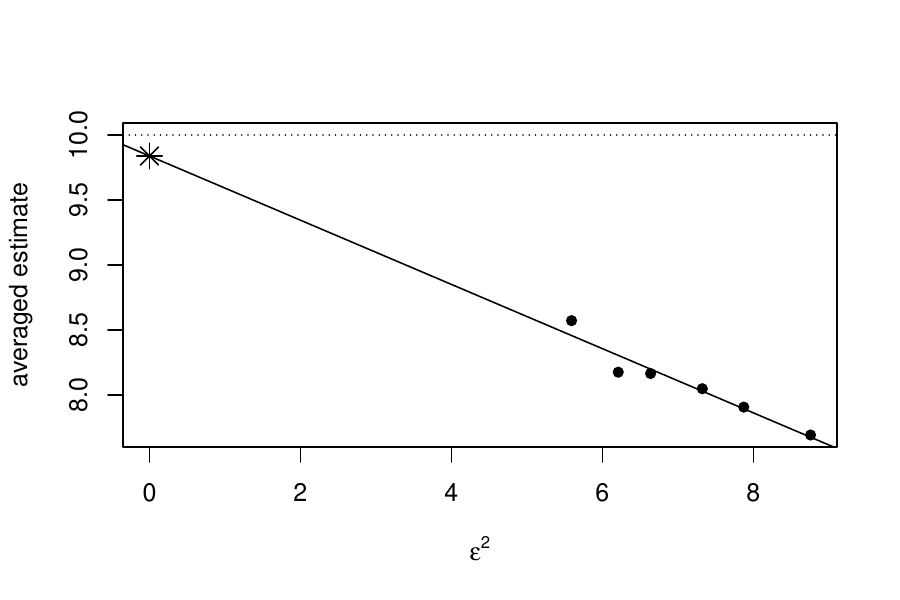}
\caption{The correction on one sample of size $1000$ from the standard Gaussian distribution with $d=10$. The points are the averaged estimates at six radii, plotted against $\epsilon^{2}$, and the line is the least-squares fit. Its intercept, marked by a star, is the corrected estimate. The dotted line is the true dimension. The sample is that of Table~\ref{tab:example}.}
\label{fig:extrap}
\end{figure}

By Theorem~\ref{thm:avgbias}, an average of local estimates over a set $A$ targets
\[
  D_A(\epsilon)=d+\bar\beta_A\,\epsilon^{2}+O(\epsilon^{4}).
\]
The coefficient $\bar\beta_A$ depends on the unknown density and on the set $A$, so it cannot be computed. But the form of the leading term is known, and that is enough: as a function of $\epsilon^{2}$ the target is a straight line with intercept $d$, up to terms of order $\epsilon^{4}$, provided the same set $A$ is used at every radius. We compute the average at several radii, over the same points each time, and take the intercept of the fitted line. Figure~\ref{fig:extrap} shows the idea on one sample.

Choose radii $0<\epsilon_1<\dots<\epsilon_K$ with $K\ge 2$. Let $J$ be the set of points with at least three neighbours in the ball of the smallest radius $\epsilon_1$. These points have at least three neighbours at every larger radius as well. In the notation of Section~\ref{sec:background}, $J=J(\epsilon_1)$, so that $y_1=\hat d(\epsilon_1)$, while for $k>1$ the average $y_k$ is taken over fewer points than $\hat d(\epsilon_k)$. In the results below $J$ stands for the observations in a fixed set $A$. Let
\[
  y_k=\frac{1}{|J|}\sum_{j\in J}\frac{m_j(\epsilon_k)-1}{S_j(\epsilon_k)},
  \qquad x_k=\epsilon_k^{2},
\]
where $m_j(\epsilon)$ and $S_j(\epsilon)$ are the count and the sum of Section~\ref{sec:background} computed in $B_\epsilon(X_j)$, and let
\[
  \bar x=\frac1K\sum_k x_k,\qquad \bar y=\frac1K\sum_k y_k,\qquad
  S_{xx}=\sum_k(x_k-\bar x)^{2}.
\]
The corrected estimator is the least-squares intercept of $y$ on $x$,
\begin{equation}
  \hat d_0=\bar y-\hat b\,\bar x,\qquad
  \hat b=\frac{\sum_k(x_k-\bar x)(y_k-\bar y)}{S_{xx}} .
  \label{eq:intercept}
\end{equation}

\begin{lemma}
\label{lem:weights}
$\hat d_0=\sum_k w_k\,y_k$ with $w_k=1/K-\bar x\,(x_k-\bar x)/S_{xx}$, and
\[
  \sum_k w_k=1,\qquad \sum_k w_k\,x_k=0,\qquad
  \sum_k w_k^{2}=\frac1K+\frac{\bar x^{2}}{S_{xx}} .
\]
\end{lemma}

The first identity keeps $d$, and the second removes any term proportional to $\epsilon^{2}$. For two radii the estimator is $(x_2y_1-x_1y_2)/(x_2-x_1)$, which is Richardson extrapolation.

\subsection{Properties}

\begin{theorem}
\label{thm:correction}
Let Assumption~\ref{ass:compact} hold and let $\epsilon_K\le\epsilon_3$, with $\epsilon_3$ and $K_3$ as in Theorem~\ref{thm:avgbias}.
\begin{itemize}
\item[(a)] $\bigl|\sum_k w_k\,D_A(\epsilon_k)-d\bigr|   \le K_3\sum_k|w_k|\,\epsilon_k^{4}$.
\item[(b)] Let $J$ consist of the observations in $A$. Then $y_k\to D_A(\epsilon_k)$ in probability for each $k$ by Proposition~\ref{prop:lln}, and hence   $\hat d_0\to\sum_k w_k\,D_A(\epsilon_k)$ in probability as $n\to\infty$, whereas $y_1\to d+\bar\beta_A\,\epsilon_1^{2}+O(\epsilon_1^{4})$. 
\item[(c)] Let $\epsilon_k=c_k h$ with $0<c_1<\dots<c_K$ fixed. Then the weights $w_k$ do not depend on $h$, the limit of $\hat d_0$ in (b) differs from $d$ by at most $K_3\bigl(\sum_k|w_k|c_k^{4}\bigr)h^{4}$, and the limit of $y_1$ differs from $d$ by $\bar\beta_A\,c_1^{2}h^{2}+O(h^{4})$.
\item[(d)] If $y_k=D_A(\epsilon_k)+\eta_k$ with the $\eta_k$ uncorrelated, of mean zero and variance $\sigma^{2}$, then $\operatorname{var}(\hat d_0)=\sigma^{2}\{1/K+\bar x^{2}/S_{xx}\}$.
\end{itemize}
\end{theorem}

Part (a) follows from Theorem~\ref{thm:avgbias} and the first two identities of Lemma~\ref{lem:weights}: multiplying $D_A(\epsilon_k)=d+\bar\beta_A x_k+\bar\lambda(\epsilon_k)$ by $w_k$ and summing leaves $d+\sum_k w_k\bar\lambda(\epsilon_k)$. The other parts are immediate.

The theorem says that the correction reduces the limiting error from order $h^{2}$ to order $h^{4}$, without any knowledge of $\bar\beta_A$. It bounds the size of the error that remains and does not determine its sign.

\begin{corollary}
\label{cor:scale}
Suppose the radii are functions of the data that are multiplied by $s$ when every observation is multiplied by $s>0$. Then $\hat d_0$ is unchanged.
\end{corollary}

The set $J$ and each $y_k$ are unchanged, because the counts and the local estimates depend only on ratios of distances to the radius. Each $x_k$ is multiplied by $s^{2}$, and the weights of Lemma~\ref{lem:weights} are unchanged by a common factor in the $x_k$.

Six remarks on the scope of these results.

\begin{itemize}
\item \emph{Only $\epsilon^{2}$ is needed as a regressor.} No odd power of $\epsilon$ appears in Theorems~\ref{thm:ballmass}, \ref{thm:bias} or \ref{thm:avgbias}. One slope is estimated, the fit is linear, and no penalty is required. A penalty applied to radii in the units of the data would destroy the invariance of Corollary~\ref{cor:scale}.
\item \emph{The line is fitted by ordinary least squares.} This makes $\hat d_0$ a linear combination of the averages $y_k$ with weights that do   not depend on their values (Lemma~\ref{lem:weights}), and the properties   above rest on that. A robust fit is a possible alternative when the   points $(x_k,y_k)$ depart from a straight line. This happens when the term of order $\epsilon^{4}$ is not negligible at the larger radii, when   the support is strongly curved on the scale of the radii, or when a   boundary contributes a term of order $\epsilon$; Figure~\ref{fig:scale} shows departures of this kind. A robust technique   would also limit the influence of the points near the edge of the data, whose balls are truncated and hold few neighbours, and whose bias this correction does not remove. We have not studied such variants. A robust   fit is no longer a fixed linear combination of the $y_k$, so the   identities of Lemma~\ref{lem:weights} do not apply to it, and with six radii there is little information beyond a slope.
\item \emph{The same points must be used at every radius.} If the points were selected separately at each radius, more would qualify at the larger radii, $\bar\beta_A$ would change from one radius to the next, and the   relation between $y_k$ and $x_k$ would not be linear to leading order. This is why $J$ is fixed at the smallest radius.
\item \emph{The set of points and the radii are treated as fixed.} In the theorem $A$ is a fixed set and the radii are constants. In the algorithm $J$ and the radii are computed from the data. We do not analyse the effect   of this.
\item \emph{The correction costs variance.} By (d) the variance is multiplied by $1/K+\bar x^{2}/S_{xx}$ relative to a single radius with the same noise. The radii cannot be taken close to zero, so $\bar x^{2}/S_{xx}$ is not small.
\item \emph{Part (d) is idealised.} The $y_k$ are computed from one sample and from nested balls, and are positively correlated. Part (d) should be read as a guide to the size of the effect.

\end{itemize}

When the support has a boundary, the points within $\epsilon$ of it give the averaged estimator a bias of order $\epsilon$ (Section~\ref{sec:discussion}), which this correction does not remove.

\subsection{Algorithm}

The input is a set of $n$ points in $\mathbb{R}^{p}$.

\begin{itemize}
\item \emph{Distances.} Compute the distances between all pairs of points. A
  point is not counted among its own neighbours.
\item \emph{Radii.} For each $k$ in $\{10,15,20,30,40,60\}$ let $\epsilon_k$
  be the median, over the points, of the distance to the $k$th nearest
  neighbour.
\item \emph{Points.} Let $J$ be the set of points with at least three
  neighbours inside the ball of the smallest radius.
\item \emph{Local estimates.} For each radius $\epsilon_k$ and each point in
  $J$, compute $(m-1)/\sum_i\log(\epsilon_k/r_i)$ from the $m$ neighbours
  inside the ball of radius $\epsilon_k$.
\item \emph{Average.} Let $y_k$ be the mean of these local estimates over
  $J$, with equal weights, without trimming or pooling.
\item \emph{Correction.} Regress $y_k$ on $\epsilon_k^{2}$ by least squares.
  The intercept is $\hat d_0$.
\end{itemize}

The radii are medians of neighbour distances, so they scale with the data and Corollary~\ref{cor:scale} applies. The smallest radius holds about ten neighbours at a typical point. The method has no tuning parameter other than the set of $k$.

\subsection{An example}

\begin{figure}[H]
\centering
\includegraphics[width=0.85\textwidth]{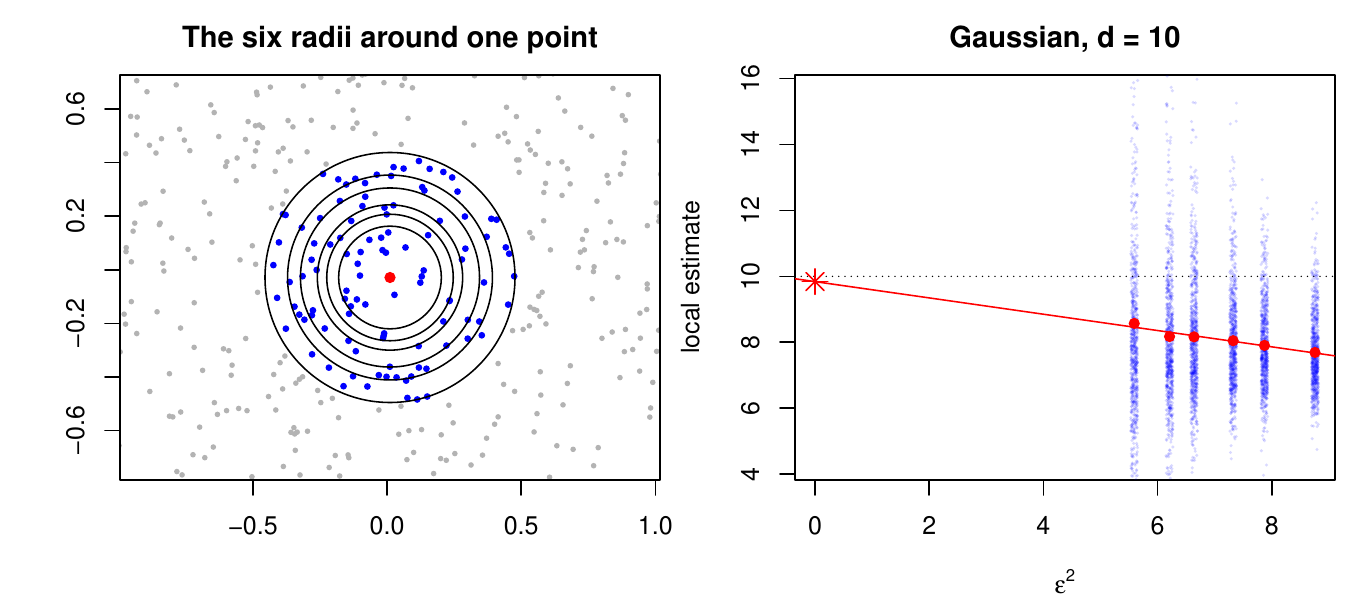}
\caption{Left: the six radii around one point of a two-dimensional sample. Right: the sample of Table~\ref{tab:example}. The small points are the local estimates at each of the six radii, the large points their averages, and the line is fitted to the averages. The star is the corrected estimate and the dotted line the true dimension.}
\label{fig:method}
\end{figure}

Table~\ref{tab:example} shows the steps for one sample of $n=1000$ points from the standard Gaussian distribution with $d=10$, placed in $\mathbb{R}^{20}$ by a random orthogonal transformation. The average is below $10$ at every radius and decreases steadily as the radius grows. The six values lie close to a straight line in $\epsilon^{2}$, with slope $-0.247$, and its intercept is $\hat d_0=9.84$, against $8.57$ at the smallest radius. For these radii $1/K+\bar x^{2}/S_{xx}=7.7$, so part (d) suggests a standard deviation about $2.8$ times that of a single radius. Figure~\ref{fig:method} shows the same sample in more detail, with the local estimates behind each average.

\begin{table}[H]
\centering
\caption{The correction on one sample of size $1000$ from the standard
Gaussian distribution with $d=10$.}
\label{tab:example}
\begin{tabular}{ccccc}
\toprule
$k$ & $\epsilon_k$ & $\epsilon_k^{2}$ & $y_k$ & $w_k$ \\
\midrule
10 & 2.365 & 5.591 & 8.570 & $\phantom{-}1.729$ \\
15 & 2.492 & 6.210 & 8.174 & $\phantom{-}1.073$ \\
20 & 2.576 & 6.638 & 8.163 & $\phantom{-}0.619$ \\
30 & 2.706 & 7.323 & 8.046 & $-0.107$ \\
40 & 2.806 & 7.872 & 7.905 & $-0.689$ \\
60 & 2.959 & 8.757 & 7.690 & $-1.626$ \\
\bottomrule
\end{tabular}
\end{table}

One sample shows the mechanism but not the size of the gain. Over repeated samples in this setting the average at the smallest radius has mean $8.64$ and standard deviation $0.16$ (Table~\ref{tab:averaging}), and the corrected estimator has mean $10.31$ and standard deviation $0.36$ (Section~\ref{sec:numerical}). The bias changes from $-1.36$ to $+0.31$, and the standard deviation increases by a factor of a little over two, less than (d) suggests. On average the corrected estimate is slightly above the true value in this setting, which is consistent with the theorem, since it bounds the remaining error without fixing its sign.


\section{Curved supports}
\label{sec:manifold}

So far the support has been flat. Data that lie on a sphere or on a rolled sheet do not fit that description, and the question is what happens to the bias and to the correction. The answer is that the form of the results is unchanged. Curvature adds a term of order $\epsilon^{2}$ to the bias, of the same kind as the term that comes from the density, and the correction removes both.

\subsection{Setting}

Let $M\subset\mathbb{R}^{p}$ be an embedded submanifold of dimension $d$ and class $C^{4}$, and let the observations have density $f$ with respect to the $d$-dimensional volume measure of $M$. Distances are Euclidean distances in $\mathbb{R}^{p}$, as in the estimator, and $N(P,r)$ is the probability of the Euclidean ball $B_r(P)$.

\begin{assumption}
\label{ass:sheet}
For the point $P\in M$ there is $r_0>0$ such that the part of $M$ inside $B_{r_0}(P)$ is the part inside that ball of the graph of a $C^{4}$ function, defined on a neighbourhood of the closed ball of radius $r_0$ in the tangent space of $M$ at $P$, whose derivatives of orders two to four are bounded by a constant. In the coordinates of the tangent space $f$ and its derivatives up to order four are continuous and bounded by a constant, and $f(P)>0$.
\end{assumption}

The first part says that near $P$ the manifold is a single smooth sheet. It holds at every point of a compact $C^{4}$ manifold without boundary, for $r_0$ small enough and with the same $r_0$ at every point. It fails near a boundary, and it fails if another part of the manifold comes within $r_0$ of $P$, as happens between the layers of a tightly rolled sheet.

Let $B$ denote the second fundamental form of $M$ at $P$. In an orthonormal basis of the tangent space its components $B_{ij}$ are vectors normal to $M$, and we write
\[
  |B|^{2}=\sum_{i,j=1}^{d}|B_{ij}|^{2},\qquad H=\sum_{i=1}^{d}B_{ii}
\]
for its squared norm and its trace. For a hypersurface with principal curvatures $\kappa_1,\dots,\kappa_d$, $|B|^{2}=\sum_i\kappa_i^{2}$ and $|H|^{2}=(\sum_i\kappa_i)^{2}$.

\subsection{The probability of a small ball}

\begin{theorem}
\label{thm:curved}
Under Assumption~\ref{ass:sheet} there are $r_1>0$ and $K_M<\infty$ such that, for $0<r\le r_1$,
\[
  N(P,r)=f(P)\,V_d\,r^{d}\bigl\{1+a_M(P)\,r^{2}+\rho_M(r)\bigr\},
  \qquad |\rho_M(r)|\le K_M\,r^{4},
\]
with
\[
  a_M(P)=\frac{\Delta_M f(P)}{2(d+2)\,f(P)}
  +\frac{2|B|^{2}-|H|^{2}}{8(d+2)},
\]
where $\Delta_M$ is the Laplace--Beltrami operator of $M$.
\end{theorem}

The first part of $a_M$ is the coefficient of Theorem~\ref{thm:ballmass}, with the Laplacian taken along the manifold. The second part is due to curvature and is present even when the density is uniform. It is the net result of two effects. A curved piece of surface has more area than its projection on the tangent space, which adds $|B|^{2}/\{2(d+2)\}$. And a point of the surface is further from $P$ than its projection is, so the ball reaches less far along the surface, which subtracts $(|H|^{2}+2|B|^{2})/\{8(d+2)\}$. As in the flat case there is no term in $r$ or $r^{3}$: the terms of odd order are odd functions of the direction in the tangent space and integrate to zero. For a flat support $B=0$ and the theorem reduces to Theorem~\ref{thm:ballmass}.

For a uniform density the curvature term is known in differential geometry \citep{karp1989volume}. An expansion that includes the density was obtained by \citet{hein2007graph} for smooth kernels, in their study of graph Laplacians; its curvature term agrees with ours by the Gauss equation. We give a proof in Appendix~\ref{app:curved} for the ball, with a remainder of order $r^{4}$ and no term of odd order, because the results below need both.

\subsection{The bias and the correction}

Theorems~\ref{thm:limit}, \ref{thm:bias} and \ref{thm:avgbias} and the results of Section~\ref{sec:correction} used the probability of a ball only through its expansion. They therefore carry over.

\begin{corollary}
\label{cor:curvedbias}
Under Assumption~\ref{ass:sheet} the conclusions of Theorems~\ref{thm:limit} and \ref{thm:bias} hold, with $\beta(P)$ replaced by
\[
  \beta_M(P)=\frac{2d}{d+2}\,a_M(P)
  =\frac{d\,\Delta_M f(P)}{(d+2)^{2}f(P)}
  +\frac{d\,(2|B|^{2}-|H|^{2})}{4(d+2)^{2}} .
\]
\end{corollary}

\begin{corollary}
\label{cor:curvedcorr}
Let $A\subset M$ be compact with $P(X\in A)>0$, let Assumption~\ref{ass:sheet} hold at every point of $A$ with the same constants, and let $f$ be bounded below on $A$ by a positive number. Then, with this hypothesis in place of Assumption~\ref{ass:compact}, Theorem~\ref{thm:avgbias} holds with $\bar\beta_A=E\{\beta_M(X)\mid X\in A\}$, and Proposition~\ref{prop:lln}, Lemma~\ref{lem:weights}, Theorem~\ref{thm:correction} and Corollary~\ref{cor:scale} hold without change.
\end{corollary}

The correction does not need to know where the term of order $\epsilon^{2}$ comes from. The intercept of the line in $\epsilon^{2}$ removes the sum of the density term and the curvature term.

Averaging behaves differently from the flat case.

\begin{proposition}
\label{prop:curvedavg}
Let $M$ be compact and without boundary, and let $f$ be positive and twice continuously differentiable on $M$. If $X$ has density $f$, then
\[
  E\{\beta_M(X)\}=\frac{d}{4(d+2)^{2}}\,E\bigl\{2|B(X)|^{2}-|H(X)|^{2}\bigr\}.
\]
\end{proposition}

\begin{proof}
The density part of $\beta_M$ contributes a multiple of $\int_M\Delta_M f$, which is zero on a compact manifold without boundary by the divergence theorem. The curvature part is integrated as it stands.
\end{proof}

So the part of the bias that comes from the density still averages to zero when all points have equal weight, as in Proposition~\ref{prop:cancel}. The part that comes from curvature in general does not. On a curved support an averaged estimator can therefore have a bias of order $\epsilon^{2}$ even if the density is uniform and no point is left out, and averaging alone does not remove it.

The sign of $2|B|^{2}-|H|^{2}$ depends on the dimension. For a curve it equals $\kappa^{2}$, which is positive. For a surface each normal direction contributes the square of the difference of the two principal curvatures in that direction, so the quantity is non-negative, and it vanishes where the two are equal. For $d\ge 3$ it can have either sign: it is negative on a sphere, where it equals $-d(d-2)/\varrho^{2}$ for radius $\varrho$, and positive on a cylinder with one non-zero principal curvature.

\subsection{Examples}

\emph{Spheres.} On a sphere of dimension $d$ and radius $\varrho$, $|B|^{2}=d/\varrho^{2}$ and $|H|^{2}=d^{2}/\varrho^{2}$, so for the uniform distribution
\[
  a_M=-\frac{d(d-2)}{8(d+2)\varrho^{2}},\qquad
  \beta_M=-\frac{d^{2}(d-2)}{4(d+2)^{2}\varrho^{2}} .
\]
The bias is the same at every point, so for $d\ge 3$ nothing cancels. Two cases can be checked exactly for $\varrho=1$. For $d=2$ the Euclidean ball of radius $r$ cuts out a cap of area exactly $\pi r^{2}$, in agreement with $a_M=0$. For $d=4$ the probability of the ball is proportional to $r^{4}(1-r^{2}/6)$ exactly, in agreement with $a_M=-1/6$, and the limit of the estimator is
\[
  d_\infty=\frac{4(1-\epsilon^{2}/6)}{1-\epsilon^{2}/9}
  =4-\tfrac{2}{9}\,\epsilon^{2}+O(\epsilon^{4}),
\]
in agreement with $\beta_M=-2/9$.

\emph{A flat torus.} The set $\{(\cos u,\sin u,\cos v,\sin v)\}\subset\mathbb{R}^{4}$ has dimension two. With $u$ and $v$ uniform the density is uniform, so the density term is zero. The second fundamental form has $|B|^{2}=|H|^{2}=2$ at every point, which gives $a_M=\beta_M=1/16$. The theory therefore predicts an averaged estimate of $2+\epsilon^{2}/16$ at radius $\epsilon$, above the true dimension, and a corrected estimate close to $2$. Table~\ref{tab:torus} shows both for samples of size $2000$. At $\epsilon=0.5$ the averaged estimate agrees with the prediction to within its standard error. At $\epsilon=0.8$ it exceeds the prediction by a small but clear amount, which is the term of order $\epsilon^{4}$. The corrected estimate is within one standard error of $2$.

\begin{table}[H]
\centering
\caption{The flat torus in $\mathbb{R}^{4}$, with uniform density and
dimension two. Means over 20 samples of size 2000, with standard errors in
parentheses.}
\label{tab:torus}
\begin{tabular}{lcc}
\toprule
 & Estimate & Predicted \\
\midrule
Averaged, $\epsilon=0.5$ & $2.0165$ $(0.0019)$ & $2.0156$ \\
Averaged, $\epsilon=0.8$ & $2.0446$ $(0.0009)$ & $2.0400$ \\
Corrected & $1.9988$ $(0.0030)$ & $2$ \\
\bottomrule
\end{tabular}
\end{table}

\subsection{Scope of the results}

Assumption~\ref{ass:sheet} describes a manifold that is a single smooth sheet near each point. Three situations fall outside it. Near a boundary the ball is truncated and the bias is of a different order; we return to this in Section~\ref{sec:discussion}. Where two parts of the manifold pass close to each other, as between the layers of a rolled sheet, the radius has to stay below the distance between them. And for data that lie near the manifold but not on it, the radius has to stay above the scale of the noise. The assumptions of Sections~\ref{sec:averaging} and~\ref{sec:correction} are kept as they were.


\section{Numerical results}
\label{sec:numerical}

\subsection{Settings and estimators}

We compare thirteen estimators on ten synthetic settings. The settings are of three kinds, chosen to match the cases of the theory, and each kind is taken at dimensions $5$, $10$ and $20$.

\begin{itemize}
\item \emph{Flat support, smooth density.} A standard Gaussian of dimension $5$, $10$ and $20$, placed in $\mathbb{R}^{15}$, $\mathbb{R}^{20}$ and $\mathbb{R}^{30}$ by a random orthogonal transformation. This is the case of Sections~\ref{sec:bias} to \ref{sec:correction}. 
\item \emph{Curved support.} The uniform distribution on the unit spheres $S^{5}\subset\mathbb{R}^{6}$, $S^{10}\subset\mathbb{R}^{11}$ and $S^{20}\subset\mathbb{R}^{21}$, which is the case of Section~\ref{sec:manifold}, and a Swiss roll in $\mathbb{R}^{3}$, which is a rolled sheet of dimension two with edges (Figure~\ref{fig:swiss}). 
\item \emph{Flat support with a boundary.} The uniform distribution on a hypercube of dimension $5$, $10$ and $20$, placed in $\mathbb{R}^{15}$, $\mathbb{R}^{20}$ and $\mathbb{R}^{30}$ in the same way. Here the assumptions fail at the points near the faces, and in dimension $20$ that is nearly every point.
\end{itemize}

Each data set has $n=1000$ points, and each setting is repeated on $100$ independent data sets. All estimators see the same data sets.

The estimators are the corrected estimator of Section~\ref{sec:correction}, computed by the algorithm given there with the same six values of $k$ in every setting, and twelve others from the maximum-likelihood family: the fixed-radius estimator of \citet{cabrera1993applications}; the estimator of \citet{levina2004maximum}; its pooled form \citep{mackay2005comments}; the two MiND estimators \citep{rozza2012novel}, one integer-valued and one continuous; the two-nearest-neighbour estimator, TwoNN \citep{Facco_2017}, in its maximum-likelihood form; the tight local estimator, TLE \citep{amsaleg2022intrinsicdimensionalityestimationtight}; GeoMLE and fastGeoMLE \citep{pmlr-v101-gomtsyan19a}; ABIDE \citep{dinoia2026scale}, which chooses the size of each neighbourhood from the data; and the two forms of SIDE \citep{hino2017ider}. Where an R package exists we use it: \texttt{ider} for the Levina--Bickel estimator and SIDE, and \texttt{intrinsicDimension} for the pooled estimator and MiND. We know of no R implementation of TLE, of the GeoMLE estimators or of ABIDE, and we translated existing Python code for them. TwoNN is computed from its formula.

The settings of the estimators are as follows. The Levina--Bickel estimator averages over $10$ to $20$ neighbours. The pooled estimator, MiND, TLE and the estimator of Cabrera (1993) use $20$ neighbours, the last through a radius at which the median ball holds $20$. MiND and SIDE search over dimensions up to the ambient dimension; for SIDE the default upper limit of the package is five, which is below the truth in most of our settings. GeoMLE estimators use the default settings of their authors: $10$ to $40$ neighbours and ten repetitions of $20$ bootstrap samples. TwoNN has no setting. ABIDE uses the default settings of its authors: at most $100$ neighbours and a test level of $10^{-6}$. Details and the code are in Appendix~\ref{app:simulations}.

The criterion is the root mean squared error (RMSE) over the $100$ data sets. To compare across settings we also divide it by the true dimension.

\subsection{Accuracy}

\begin{table}[H]
\centering
\caption{Root mean squared error over 100 data sets of size 1000. G, S and H denote Gaussian, sphere and hypercube, with the dimension as subscript; SR is the Swiss roll. The last column is the mean over the ten settings of RMSE divided by the true dimension, in per cent. The smallest value in each column is in bold. Cabrera BC is the corrected estimator of Section~\ref{sec:correction}.}
\label{tab:rmse}
\vspace{4pt}
\small
\setlength{\tabcolsep}{3.5pt}
\begin{tabular}{lccccccccccc}
\toprule
 & G$_5$ & G$_{10}$ & G$_{20}$ & S$_5$ & S$_{10}$ & S$_{20}$ & SR & H$_5$ & H$_{10}$ & H$_{20}$ & Mean \\
\midrule
Cabrera BC & 0.12 & 0.47 & \textbf{1.19} & 0.11 & 0.31 & 1.09 & 0.07 & 0.37 & 1.09 & 1.61 & \textbf{5.4} \\
fastGeoMLE         & 0.25 & 0.78 & 1.60 & 0.13 & 0.45 & 0.88 & 0.36 & 0.25 & \textbf{0.85} & \textbf{0.99} & 6.9 \\
Levina--Bickel     & 0.41 & \textbf{0.30} & 3.94 & 0.24 & 0.48 & 3.68 & 0.10 & 0.20 & 1.34 & 4.80 & 10.6 \\
TwoNN              & 0.20 & 0.52 & 3.48 & 0.18 & 0.79 & 3.54 & 0.08 & 0.41 & 1.55 & 4.86 & 10.8 \\
GeoMLE             & 0.78 & 1.70 & 2.31 & 0.15 & 0.32 & \textbf{0.66} & 0.58 & 0.33 & 1.07 & 1.64 & 10.8 \\
TLE                & 0.24 & 0.87 & 5.49 & 0.42 & \textbf{0.28} & 3.91 & 0.13 & \textbf{0.15} & 1.36 & 5.40 & 12.2 \\
Cabrera (1993)     & 0.06 & 1.14 & 5.42 & 0.05 & 0.93 & 4.54 & 0.02 & 0.41 & 1.79 & 5.68 & 12.8 \\
MiND, continuous   & 0.07 & 0.90 & 4.79 & 0.15 & 1.08 & 4.60 & 0.00 & 0.52 & 1.89 & 5.70 & 12.9 \\
MiND, integer      & \textbf{0.00} & 1.00 & 4.96 & \textbf{0.00} & 1.00 & 4.69 & \textbf{0.00} & 0.66 & 2.00 & 5.88 & 13.1 \\
Pooled MLE         & 0.07 & 1.16 & 5.43 & 0.19 & 1.26 & 5.10 & 0.07 & 0.61 & 2.07 & 6.10 & 14.9 \\
ABIDE              & 0.32 & 1.52 & 5.70 & 0.39 & 2.02 & 6.96 & 0.07 & 0.79 & 2.36 & 6.54 & 18.9 \\
SIDE, continuous   & 0.18 & 1.68 & 7.35 & 0.81 & 2.81 & 7.61 & 0.12 & 0.80 & 2.57 & 6.89 & 22.2 \\
SIDE, integer      & 0.53 & 2.00 & 6.89 & 1.02 & 2.66 & 6.63 & 0.25 & 1.18 & 2.76 & 7.13 & 24.4 \\
\bottomrule
\end{tabular}
\end{table}
\begin{figure}[H]
\centering
\includegraphics[width=0.81\textwidth]{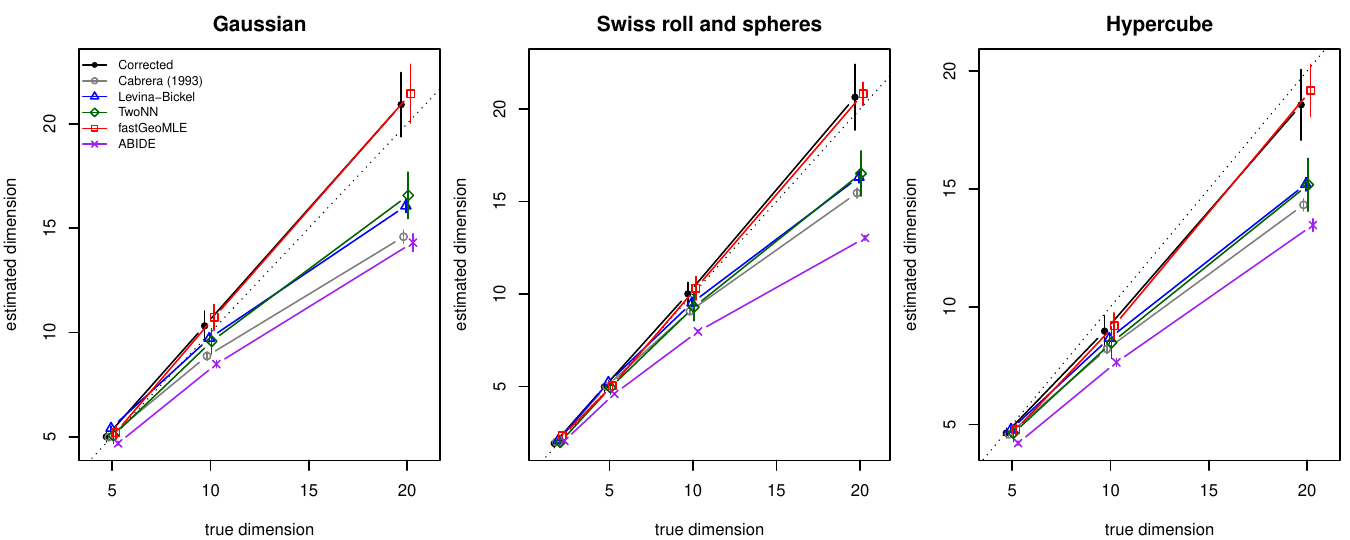}
\caption{Estimated against true dimension for six of the estimators: mean
over the 100 data sets, with two standard deviations either side. The
points are displaced sideways for legibility, and the dotted line marks a
correct estimate.}
\label{fig:truth}
\end{figure}

Table~\ref{tab:rmse} gives the results, with the estimators ordered by the last column, and Figure~\ref{fig:truth} shows the means and the spread for six of them. No estimator is best everywhere. In dimension five or less several estimators are accurate, and the integer-valued MiND estimator has no error in three settings, where it returns the correct integer in every data set. The differences appear as the dimension grows. In each of the three settings of dimension $20$, ten of the thirteen estimators have an error above $3.4$, which is more than a sixth of the quantity being estimated. The three with smaller errors are the corrected estimator and the two GeoMLE estimators, which are the ones that extrapolate.

\begin{figure}[H]
\centering
\includegraphics[width=0.74\textwidth]{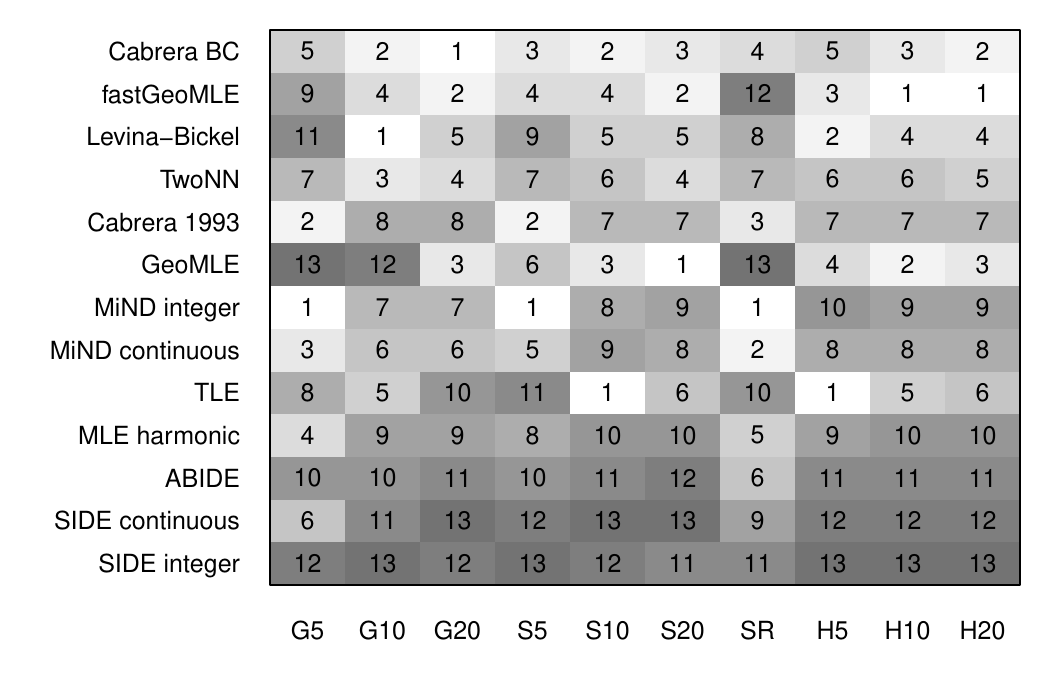}
\caption{Rank of each estimator in each setting, by RMSE; rank $1$ is the smallest error and darker cells are higher ranks. The estimators are ordered by their mean rank.}
\label{fig:ranks}
\end{figure}

The corrected estimator has the smallest error in one setting, the Gaussian of dimension $20$. Its merit is that it has no bad setting: it is among the five best in each of the ten, and its mean relative error, $5.4$ per cent, is the smallest, followed by $6.9$ per cent for fastGeoMLE and $10.6$ per cent for the Levina-Bickel estimator. The difference from fastGeoMLE in this column comes from the Swiss roll, where that estimator overshoots; without that setting the two means are nearly equal, at about $5.6$ per cent. Table~\ref{tab:wins} counts, for each of the other estimators, the settings in which the corrected estimator has the smaller error, and Figure~\ref{fig:ranks} gives the rank of every estimator in every setting. In total the corrected estimator has the smaller error in $100$ of the $120$ comparisons, and against no estimator is it fewer than six of ten. On the Swiss roll the corrected estimator, the pooled estimator and ABIDE have the same error to two decimals, and the comparison there rests on the third. The settings contain no noise. ABIDE is designed for data observed with noise, which they do not test.

\begin{table}[H]
\centering
\caption{Number of settings, out of ten, in which the corrected estimator
has a smaller RMSE than each of the other estimators.}
\label{tab:wins}
\small
\begin{tabular}{lc@{\hspace{2.5em}}lc}
\toprule
Estimator & Settings & Estimator & Settings \\
\midrule
SIDE, integer    & 10 & MiND, continuous & 8 \\
SIDE, continuous & 10 & TLE              & 8 \\
TwoNN            & 10 & Cabrera (1993)   & 7 \\
ABIDE            & 10 & GeoMLE           & 7 \\
Pooled MLE       & 9  & MiND, integer    & 7 \\
Levina-Bickel   & 8  & fastGeoMLE       & 6 \\
\bottomrule
\end{tabular}
\end{table}

The estimator of Cabrera (1993) is the natural reference, since the corrected estimator is built on the same two local statistics, the count and the sum of logarithms. The two differ in the extrapolation over six radii and in two smaller respects: the earlier estimator uses $m/S$ where we use $(m-1)/S$, and it combines the points by a trimmed mean. In low dimension the earlier estimator is already accurate, and the corrected one is slightly less so at G$_5$, at S$_5$ and on the Swiss roll. From dimension ten upwards the corrected estimator has the smaller error in every setting, and at dimension $20$ by a factor of more than four on the Gaussian and the sphere and more than three on the hypercube.

\subsection{The corrected estimator by kind of setting}

\begin{table}[H]
\centering
\caption{The corrected estimator: mean and standard deviation over the 100
data sets.}
\label{tab:bcmeans}
\small
\setlength{\tabcolsep}{4pt}
\begin{tabular}{lcccccccccc}
\toprule
 & G$_5$ & G$_{10}$ & G$_{20}$ & S$_5$ & S$_{10}$ & S$_{20}$ & SR & H$_5$ & H$_{10}$ & H$_{20}$ \\
\midrule
True dimension & 5 & 10 & 20 & 5 & 10 & 20 & 2 & 5 & 10 & 20 \\
Mean & 5.00 & 10.31 & 20.92 & 4.99 & 10.01 & 20.64 & 1.93 & 4.64 & 8.96 & 18.57 \\
Standard deviation & 0.12 & 0.36 & 0.77 & 0.11 & 0.31 & 0.89 & 0.02 & 0.10 & 0.33 & 0.75 \\
\bottomrule
\end{tabular}
\end{table}

Table~\ref{tab:bcmeans} separates the error of the corrected estimator into its mean and its spread, and the three kinds of setting behave differently.

On the spheres of dimension five and ten the mean is within one hundredth of the truth and the error is almost entirely variance. The uniform distribution on a sphere has a bias coefficient that is the same at every point, about $-0.38$ on $S^{5}$, $-1.39$ on $S^{10}$ and $-3.72$ on $S^{20}$ by the formula of Section~\ref{sec:manifold}, and in these two settings the correction removes its effect. On $S^{20}$ the mean is above the truth by $0.64$, and the two GeoMLE estimators have the smaller error there.

On the Gaussians the mean is close to the truth at dimension five and above it at dimensions ten and $20$, by $0.31$ and $0.92$. At dimension ten the uncorrected average over the same points lies between $7.7$ and $8.6$ at the six radii (Table~\ref{tab:example}), so the correction removes most of a large negative bias and leaves a small positive one. Theorem~\ref{thm:correction} bounds the size of what remains, which is of order $\epsilon^{4}$, and says nothing about its sign. At dimension $20$ with a thousand points the radii are not small, and the remainder is visible, on the Gaussian and on the sphere. The two GeoMLE estimators, which also extrapolate, are above the truth on the Gaussian of dimension $20$ as well, with means of $22.19$ and $21.44$, while the estimators that do not extrapolate are far below it; the estimator of Cabrera (1993) has mean $14.58$. The error of the corrected estimator is the smallest in that column of Table~\ref{tab:rmse}.

On the hypercubes the mean is below the truth, by $0.36$, $1.04$ and $1.43$. We attribute this to the boundary. A point within a radius of a face has a truncated ball, and for small radii the resulting bias of the average is of order $\epsilon$ and not $\epsilon^{2}$, so a line in $\epsilon^{2}$ removes only part of it. The two GeoMLE estimators regress on the neighbour distance and on its square, which allows for a term of order $\epsilon$, and fastGeoMLE has the smaller error on all three hypercubes. We return to this in Section~\ref{sec:discussion}. The top row of Figure~\ref{fig:scale}, in the next section, shows one sample of each of the three kinds, with the averages at more radii than the six that are used.

The Swiss roll has dimension two, edges, and a density that is not uniform along the sheet. The corrected estimator gives $1.93$ with a standard deviation of $0.02$, so its error of $0.07$ is mostly bias. The error is small, but the estimator of Cabrera (1993) and the two MiND estimators do better in this setting.

By Corollary~\ref{cor:scale} the estimate does not change when the data are multiplied by a constant. On one data set from the hypercube of dimension ten, multiplying the data by $0.1$, $1$ and $10$ gave $8.90$ each time. The GeoMLE estimators do not have this property, because their regression has a fixed penalty in the units of the data: the same three scales gave $7.8$, $9.0$ and $13.6$ for GeoMLE and $7.9$, $9.2$ and $8.7$ for fastGeoMLE. Their results in Table~\ref{tab:rmse} are for data on the scale described above.

\subsection{Computational cost}

\begin{figure}[H]
\centering
\includegraphics[width=0.6\textwidth]{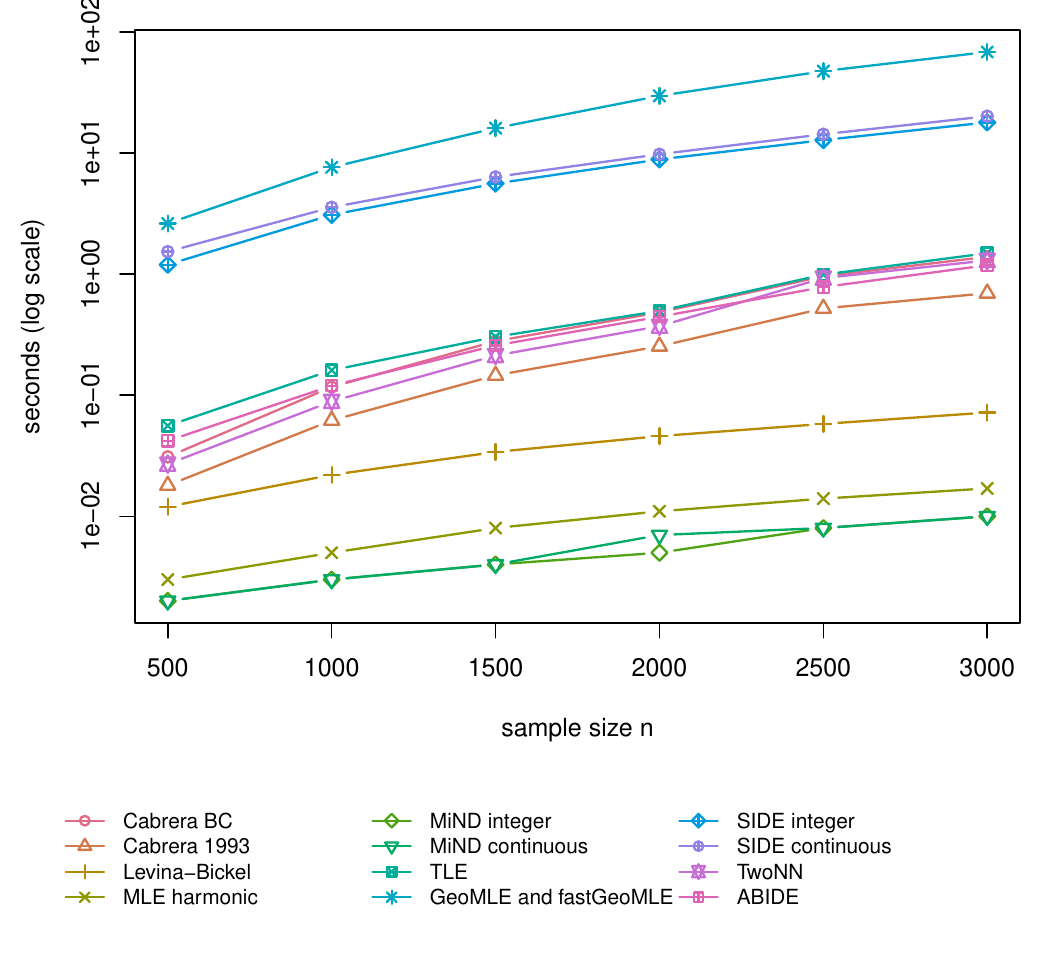}
\caption{Time to compute each estimate on one Swiss roll data set, against
the number of points.}
\label{fig:timing}
\end{figure}

Figure~\ref{fig:timing} shows the time taken on a Swiss roll as the number of points grows from $500$ to $3000$. The estimators fall into three groups. The package implementations of the Levina--Bickel, pooled and MiND estimators are the fastest and take less than a tenth of a second throughout. The fixed-radius estimator, the corrected estimator, TwoNN, ABIDE and TLE come next, at between $0.7$ and $1.5$ seconds for $3000$ points. GeoMLE and SIDE are the slowest, at $69$ and about $19$ seconds, because the first repeats its fit on bootstrap samples and the second fits a regression at every point for each candidate dimension.

The corrected estimator needs the distances between all pairs of points, which is of order $n^{2}p$ operations, and then six passes over them, one for each radius. The straight-line fit is negligible. Its cost is therefore about twice that of the fixed-radius estimator.


\section{An example with real data}
\label{sec:realdata}

\begin{figure}[H]
\centering
\includegraphics[width=0.6\textwidth]{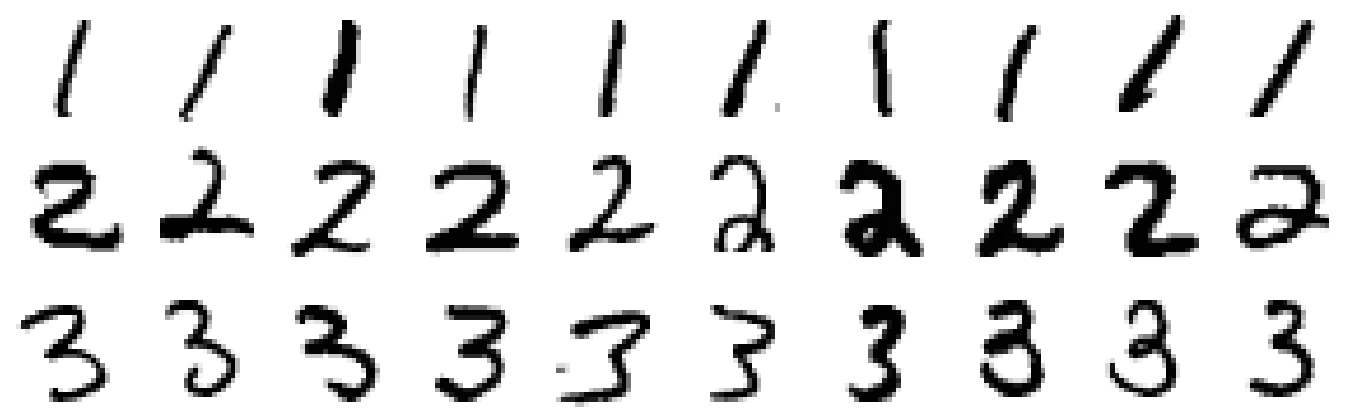}
\caption{Ten images of each of the digits 1, 2 and 3 from the MNIST
training set.}
\label{fig:digits}
\end{figure}

We apply the estimators to images of handwritten digits from the MNIST database \citep{lecun1998gradient}. Each image has $28\times28$ pixels and is treated as a point in $\mathbb{R}^{784}$, with grey levels scaled to $[0,1]$. The images of one digit form a data set. We use the digits 1, 2 and 3 of the training set, of which there are $6742$, $5958$ and $6131$ images; Figure~\ref{fig:digits} shows ten of each. The true dimension is not known. \citet{hein2005intrinsic} report estimates of $8$, $13$ and $14$ for these three digits.

\begin{figure}[H]
\centering
\includegraphics[width=0.9\textwidth]{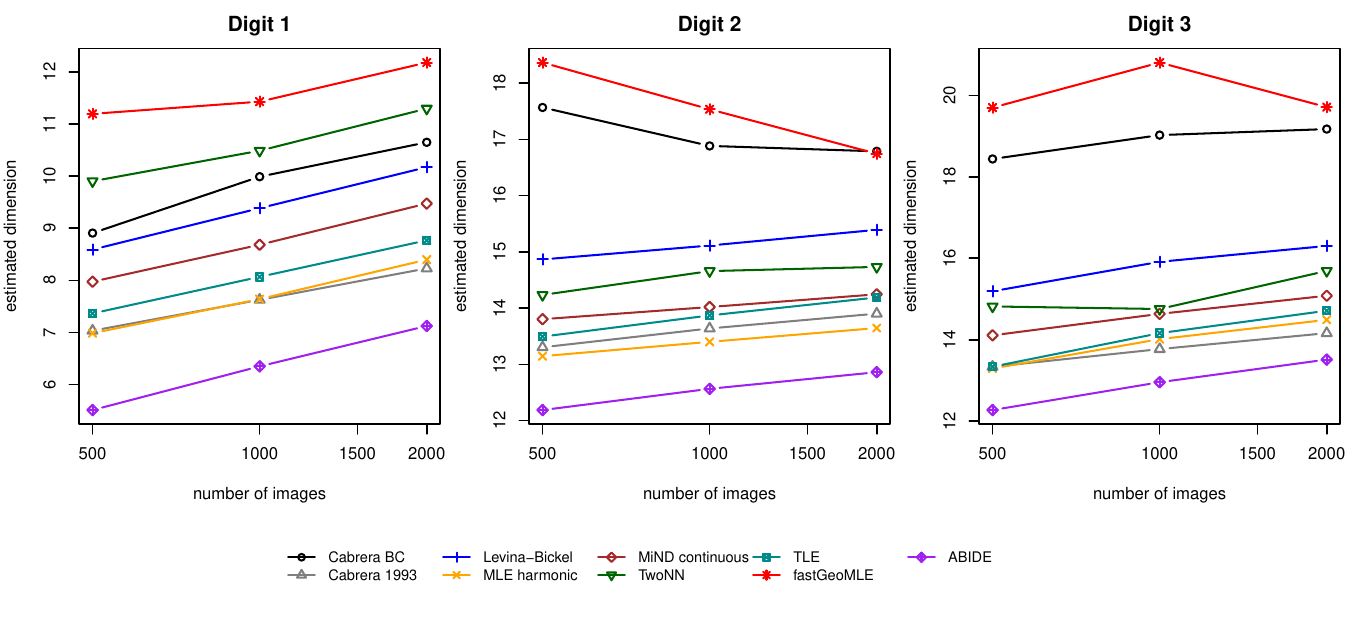}
\caption{Estimated dimension against the number of images, for the nine
estimators that were run: means over three subsamples. In the legend,
Cabrera BC is the corrected estimator and MLE harmonic the pooled
estimator.}
\label{fig:mnistn}
\end{figure}

For each digit we drew three random subsamples of $2000$ images and applied the estimators to the first $500$, the first $1000$ and all $2000$ images of each, so that the smaller samples are nested in the larger ones. Table~\ref{tab:mnist} gives the means over the three subsamples for six of the estimators, and Figure~\ref{fig:mnistn} shows them for all nine that were run. The pooled estimator, the continuous MiND estimator and TLE lie below the Levina--Bickel estimator throughout. SIDE was left out because of its cost in $784$ coordinates, the integer-valued MiND estimator was not run, and of the two GeoMLE estimators only fastGeoMLE is reported.

\begin{table}[H]
\centering
\caption{Estimated dimension of three MNIST digits at three sample sizes:
means over three subsamples.}
\label{tab:mnist}
\small
\setlength{\tabcolsep}{4pt}
\begin{tabular}{lccccccccc}
\toprule
 & \multicolumn{3}{c}{Digit 1} & \multicolumn{3}{c}{Digit 2} & \multicolumn{3}{c}{Digit 3} \\
$n$ & 500 & 1000 & 2000 & 500 & 1000 & 2000 & 500 & 1000 & 2000 \\
\midrule
Cabrera BC      & 8.91 & 9.99 & 10.65 & 17.57 & 16.88 & 16.79 & 18.44 & 19.02 & 19.17 \\
fastGeoMLE     & 11.19 & 11.43 & 12.18 & 18.37 & 17.53 & 16.74 & 19.70 & 20.80 & 19.71 \\
Levina--Bickel & 8.59 & 9.38 & 10.17 & 14.87 & 15.11 & 15.39 & 15.19 & 15.91 & 16.30 \\
TwoNN          & 9.90 & 10.49 & 11.29 & 14.24 & 14.66 & 14.73 & 14.82 & 14.75 & 15.69 \\
Cabrera (1993) & 7.03 & 7.63 & 8.23 & 13.30 & 13.64 & 13.90 & 13.34 & 13.77 & 14.16 \\
ABIDE          & 5.51 & 6.35 & 7.12 & 12.19 & 12.57 & 12.86 & 12.27 & 12.96 & 13.51 \\
\bottomrule
\end{tabular}
\end{table}

At $2000$ images every estimator orders the three digits in the same way. For the digits 2 and 3 the corrected estimator and fastGeoMLE give the largest values at every sample size, and at $2000$ images the corrected estimate exceeds that of Levina and Bickel by $1.4$ and $2.9$. For the digit 1, fastGeoMLE and TwoNN are above the corrected estimator. The values of \citet{hein2005intrinsic} are close to those of the uncorrected fixed-radius estimator, which gives $8.2$, $13.9$ and $14.2$. The gap between the estimators that extrapolate and the others is the pattern of the simulations at dimension $20$, where the others fall well below the truth. It does not show which values are closer to the truth here, since noise in the images would also raise an estimate that extrapolates to radius zero.

The estimates change with the sample size. From $500$ to $2000$ images the estimators that do not extrapolate increase for every digit, by about $0.5$ to $0.7$ for the digit 2, by $0.8$ to $1.4$ for the digit 3, and by $1.2$ to $1.6$ for the digit 1. The corrected estimate changes by $-0.8$ and $+0.7$ for the digits 2 and 3, which is of the size of its standard deviation over the three subsamples (between $0.4$ and $1.3$), but it increases by $1.7$ for the digit 1, slightly more than the others. The corresponding changes of fastGeoMLE are $-1.6$, $0.0$ and $+1.0$. The corrected estimator is also more variable than the uncorrected ones: its standard deviations lie between $0.2$ and $1.3$, against at most $0.4$ for the estimators of Cabrera (1993), Levina and Bickel, and ABIDE.

\begin{figure}[H]
\centering
\includegraphics[width=0.9\textwidth]{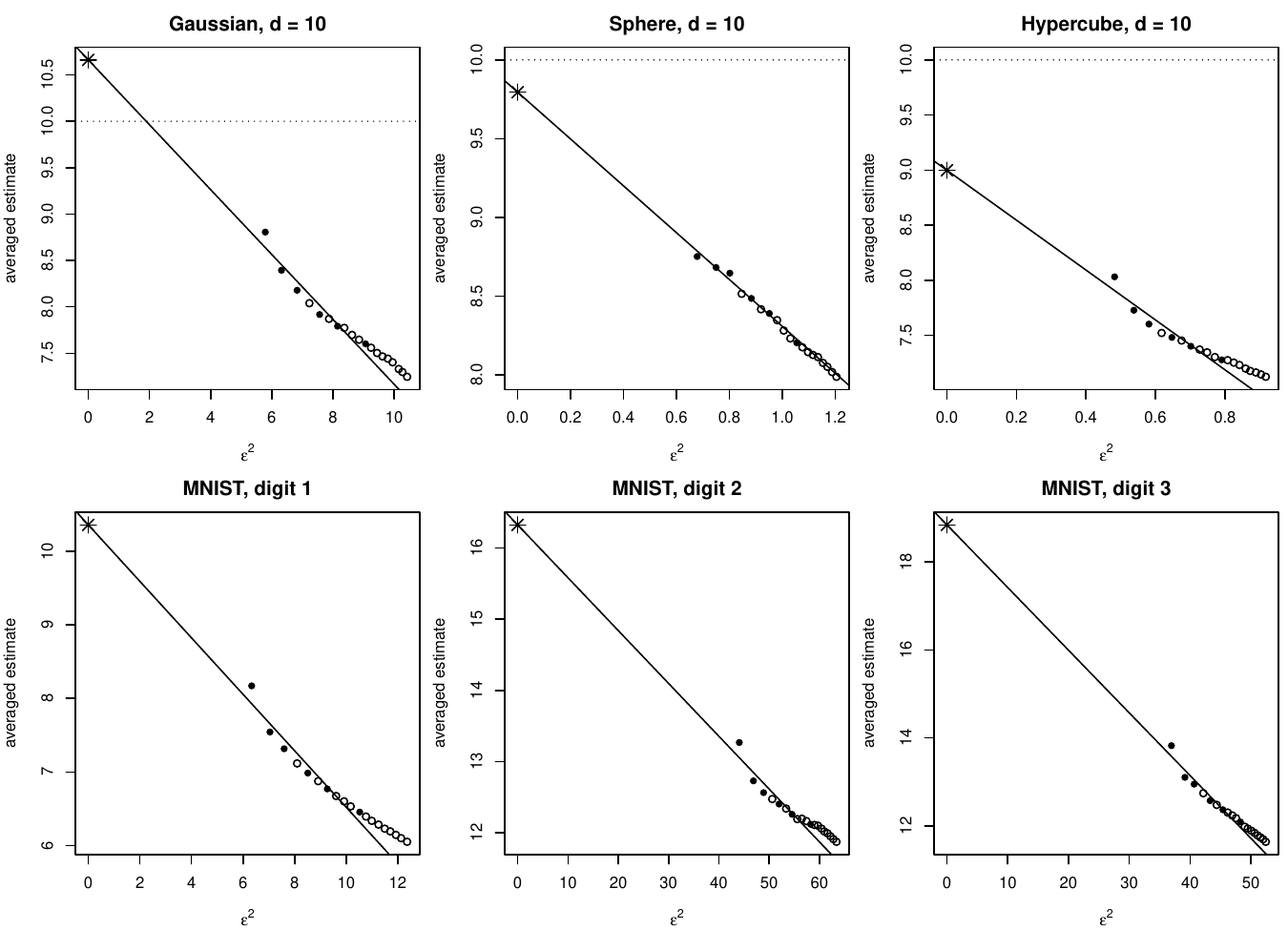}
\caption{The averaged estimate against $\epsilon^{2}$, at the radii given by the median distance to the $k$th neighbour for $k=10,15,\dots,100$, over the same points throughout. Filled points are the six radii used by the corrected estimator and the line is fitted to them. The star is the corrected estimate and the dotted line the true dimension. Top: one sample of size $1000$ from three of the simulated settings. Bottom: one sample of $2000$ images of each digit.}
\label{fig:scale}
\end{figure}

Figure~\ref{fig:scale} shows what the correction rests on. In each panel the averages decrease as the radius grows, and they lie close to a straight line in $\epsilon^{2}$, but not exactly on one. On the sphere the points follow the line closely. In the other five panels the average at the smallest radius is above the fitted line, and so are those at radii beyond the largest one used. In the simulated samples the corrected estimate is above the true dimension for the Gaussian and below it for the hypercube, as in Table~\ref{tab:bcmeans}, and on the sphere it is about $0.2$ below. For the digits the radii are far from zero compared with their range, so the extrapolation is long. For the digit 2 the averages lie between about $12$ and $13$, and the corrected estimate is near $16$. An estimate obtained in this way depends on the radii that are used, and the values for the digits should be read with that in mind.

The example does not rank the estimators. It shows that the corrected estimator can be computed on real data of high ambient dimension, that for two of the three digits it agrees more closely with fastGeoMLE than with the uncorrected estimators, and that the plot of the averages against $\epsilon^{2}$ is a useful check on the estimate.


\section{Discussion}
\label{sec:discussion}

The maximum-likelihood estimator of dimension treats the probability of a small ball as an exact power of its radius. We have shown that the first departure from the power law is a term of order $\epsilon^{2}$, with a coefficient given by the Laplacian of the density and, on a curved support, by the second fundamental form as well. Averaging over the sample does not in general remove this term. On a flat support the points with too few neighbours are left out, and in the Gaussian case those that remain have a negative mean coefficient; on a curved support the part due to curvature does not average to zero at all. Since the form of the term is known, it can be removed by fitting a straight line in $\epsilon^{2}$ over a few radii. The resulting estimator is computed from the same local statistics as the original one, was run with the same settings in every example, and does not change when the data are rescaled. In the simulations it had the smallest average relative error among thirteen maximum-likelihood estimators and was among the fifth best in every setting.

The correction has a price, which is variance. Part (d) of Theorem~\ref{thm:correction} gives the factor $1/K+\bar{x}^{2}/S_{xx}$ under an idealised model, and it is large because the radii lie well away from zero: $7.7$ in the example of Section~\ref{sec:correction}. The increase observed there was smaller, which we attribute to the positive correlation between the averages at the six radii, but it is not small. In the benchmark the standard deviation of the corrected estimator is between three and four times that of the estimator of Cabrera (1993) for the Gaussian of dimension ten, and about five times for dimension $20$. The exchange is worth making when the bias is large, which in our settings means a dimension of about ten or more. In low dimension, with a thousand points, the uncorrected estimator is already accurate and the correction has little to offer.

The main limitation is a boundary. The expansion requires the density to be smooth in a neighbourhood of the point, and so the ball must lie inside the support. For a point within a radius of a face the ball is truncated. With a uniform density a point exactly on a flat face has no bias, since half of a ball still grows as $r^{d}$, but a point at a distance between zero and $\epsilon$ from the face has a negative bias that does not decrease with $\epsilon$; for $d=2$ it exceeds $0.25$ in absolute value at a quarter of a radius from the face (Appendix~\ref{app:boundary}). For small radii the proportion of such points is of order $\epsilon$, so the average has a bias of order $\epsilon$, which a line in $\epsilon^{2}$ removes only in part. This is consistent with the hypercubes of Section~\ref{sec:numerical}, where the corrected estimator stays below the truth and fastGeoMLE, whose regression includes a linear term, does better. A linear term could be added to our fit as well. We have not pursued this, because a second coefficient would increase the variance further and because the term of order $\epsilon^{2}$ is the one the theory identifies.

Three points in the theory are left open, and we have marked them where they arise. The average is shown to converge at fixed radii and over a fixed set (Proposition~\ref{prop:lln}). Convergence to $d$ itself needs the radius to shrink while the number of neighbours grows, which we discuss in Section~\ref{sec:averaging} but do not prove. The algorithm uses one set of points at every radius, as the theory requires, but it chooses that set and the radii from the data, and it keeps the number of neighbours between $10$ and $60$ whatever the sample size. We do not analyse this case. The negative sign of the mean coefficient over the points that are kept is proved for the Gaussian only. And the remainder after the correction, of order $\epsilon^{4}$, is bounded in size but not in sign: on the Gaussians of dimension ten and $20$ and on the sphere of dimension $20$ the corrected estimator is above the truth, where the uncorrected one is below it.

Among the estimators compared, GeoMLE is the closest in spirit. \cite{pmlr-v101-gomtsyan19a} argue that the geometry of the support adds a polynomial in the neighbourhood radius to the Levina--Bickel estimate, and they remove it by a regression on the radius and its square, computed on bootstrap samples with a ridge penalty. Our results concern the fixed-radius estimator. For it they give the coefficient of the quadratic term explicitly, in terms of the density and the second fundamental form, and they show that away from a boundary there is no term of odd order. In our simulations a fit with two parameters, no penalty and no resampling was sufficient, and it does not depend on the scale of the data.

We have restricted the comparison to maximum-likelihood estimators. Other families exist, based on angles, on local principal components or on concentration of measure \citep{camastra2016intrinsic, bac2021scikit}, and we have not examined whether a correction of the same kind applies to them. The argument needs only an expansion of the probability of a small ball, so estimators built on neighbour distances are the natural candidates; an extrapolation of a related kind has been proposed for the two-nearest-neighbour estimator \citep{Capelli2026}.

Several questions remain open. The first is a correction that handles a boundary without a large cost in variance. The second is the choice of the radii: we used six values of $k$ between $10$ and $60$ throughout. A choice that adapts to $n$ and to the dimension may reduce the variance, and the example of Section~\ref{sec:realdata} suggests that on real data the estimate may depend on this choice. The third is the sample size: all our simulations use samples of size $1000$, and we have not studied how the comparison changes with $n$. The fourth is data that lie near a manifold and not on it. We expect noise to affect the smallest radii most, and these are the radii with the largest weights in the extrapolation. The adaptive choice of neighbourhood of \citet{dinoia2026scale} is aimed at this case, which our simulations do not cover.

\section*{Acknowledgement}

The estimator and methodological framework presented in this work are original contributions of the authors. Anthropic’s Claude was used as an assistive tool during manuscript preparation for translating existing published Python implementations into R, assisting with mathematical exposition and the clarity of derivations, identifying potentially relevant literature, and refining the clarity and readability of the manuscript. The authors reviewed the resulting code, mathematical arguments, references, and text, and take full responsibility for the accuracy, originality, and integrity of the work. This work was supported in part by Janssen Research and Development under Research Grant no. FP00038230.


\bibliographystyle{plainnat}
\bibliography{ref}

\appendix

\section{Proofs for flat supports}
\label{app:flat}

\subsection{Results of Section~\ref{sec:background}}

\begin{proof}[Proof of Lemma~\ref{lem:neighbours}]
Write $A=B_\epsilon(P)$ and $q=N(P,\epsilon)$, so that $0<q<1$, and let $\mu$ be the distribution of one observation. Let $I$ be the set of indices $i$ with $X_i\in A$. Fix a set of indices $I_0$ with $m\ge 1$ elements and Borel sets $B_i\subset A$, $i\in I_0$. The event that $X_i\in B_i$ for all $i\in I_0$ and $I=I_0$ is the event that $X_i\in B_i$ for $i\in I_0$ and $X_j\notin A$ for $j\notin I_0$. By independence it has probability $\prod_{i\in I_0}\mu(B_i)\,(1-q)^{n-m}$. Dividing by $P(I=I_0)=q^{m}(1-q)^{n-m}$ gives
\[
  P\bigl(X_i\in B_i,\ i\in I_0 \mid I=I_0\bigr)
  =\prod_{i\in I_0}\frac{\mu(B_i)}{q}.
\]
Products of this form determine the joint distribution, so, given $I=I_0$, the observations in $A$ are independent with common distribution $\mu(\,\cdot\cap A)/q$. This distribution is the same for every $I_0$ with $m$ elements. The event that $A$ contains $m$ observations is the union of the disjoint events $I=I_0$ over such $I_0$, and so the same holds given that event. The distance from $P$ is a function of the observation, and for $0\le r\le\epsilon$, since $B_r(P)\subset A$,
\[
  P(R\le r)=\frac{\mu\{B_r(P)\}}{q}=\frac{N(P,r)}{N(P,\epsilon)} .
\]
If $P$ is one of the observations, say $P=X_j$, the other $n-1$ observations are independent of $X_j$, and the argument applies to them conditionally on $X_j$.
\end{proof}

\begin{proof}[Proof of Proposition~\ref{prop:gamma}]
All statements are conditional on $m$. Under the power law $F(r)=(r/\epsilon)^{d}$ on $[0,\epsilon]$. For $u\ge0$ the event $U_i>u$ is the event $R_i<\epsilon e^{-u}$, and $F$ is continuous, so $P(U_i>u)=F(\epsilon e^{-u})=e^{-du}$. By Lemma~\ref{lem:neighbours} the $U_i$ are independent, and each is exponential with rate $d$. Their sum $S$ therefore has the gamma density $d^{m}s^{m-1}e^{-ds}/(m-1)!$ on $(0,\infty)$. For an integer $j$ with $1\le j\le m-1$,
\[
  E\bigl(S^{-j}\bigr)=\frac{d^{m}}{(m-1)!}\int_0^\infty s^{m-1-j}e^{-ds}\,ds
  =\frac{d^{\,j}\,(m-1-j)!}{(m-1)!},
\]
and the integral diverges for $j\ge m$. With $j=1$ and $j=2$,
\[
  E\Bigl(\frac1S\Bigr)=\frac{d}{m-1}\quad(m\ge2),\qquad
  E\Bigl(\frac1{S^{2}}\Bigr)=\frac{d^{2}}{(m-1)(m-2)}\quad(m\ge3).
\]
The first gives $E(m/S)=md/(m-1)$ and $E\{(m-1)/S\}=d$. For the variance,
\[
  \operatorname{var}\Bigl(\frac{m-1}{S}\Bigr)
  =\frac{(m-1)^{2}d^{2}}{(m-1)(m-2)}-d^{2}=\frac{d^{2}}{m-2}.
\]
\end{proof}

\subsection{Results of Section~\ref{sec:bias}}

We use two elementary facts about integrals over a ball centred at the
origin.

\begin{lemma}
\label{lem:integrals}
Let $r>0$ and write $h=(h_1,\dots,h_d)$.
\begin{itemize}
\item If $\varphi$ is integrable on $\{|h|\le r\}$ and $\varphi(-h)=-\varphi(h)$, then $\int_{|h|\le r}\varphi(h)\,dh=0$. For $i\ne j$, $\int_{|h|\le r}h_ih_j\,dh=0$.
\item For $s>-d$,
$\int_{|h|\le r}|h|^{s}\,dh=d\,V_d\,r^{d+s}/(d+s)$. Consequently $\int_{|h|\le r}h_i^{2}\,dh=V_d\,r^{d+2}/(d+2)$ for each $i$.
\end{itemize}
\end{lemma}

\begin{proof}
The ball is unchanged by $h\mapsto-h$, and this change of variable turns the integral of $\varphi$ into its negative. For $h_ih_j$ with $i\ne j$, change the sign of $h_i$ alone. For the second statement, the surface area of the sphere of radius $t$ is $d\,V_dt^{d-1}$, so in polar coordinates the integral is $d\,V_d\int_0^{r}t^{s+d-1}\,dt$. The last formula holds because the $d$ integrals $\int h_i^{2}$ are equal by symmetry and add up to $\int|h|^{2}$.
\end{proof}

\begin{proof}[Proof of Theorem~\ref{thm:ballmass}]
Fix $h$ with $|h|\le\epsilon_0$. Taylor's theorem with the remainder of Lagrange, applied to $t\mapsto f(P+th)$ on $[0,1]$, gives
\[
  f(P+h)=f(P)+L(h)+\tfrac12Q(h)+T(h)+R(h),
\]
where $L$ and $T$ are homogeneous polynomials in $h$ of degrees one and three, $Q(h)=\sum_{i,j}\partial_{ij}f(P)\,h_ih_j$, and
\[
  R(h)=\sum_{|\alpha|=4}\frac{\partial^{\alpha}f(P+\tau h)}{\alpha!}\,h^{\alpha}
\]
for some $\tau\in(0,1)$ that depends on $h$. The fourth derivatives are bounded by $M_4$. By the multinomial theorem $\sum_{|\alpha|=4}|h^{\alpha}|/\alpha!=(\sum_i|h_i|)^{4}/24$, and by the Cauchy-Schwarz inequality $\sum_i|h_i|\le d^{1/2}|h|$. Hence
\[
  |R(h)|\le M_4\,d^{2}\,|h|^{4}/24 .
\]
The function $R$ is the difference between $f(P+h)$ and a polynomial, so it is continuous. Now let $0<r\le\epsilon_0$, integrate over $\{|h|\le r\}$ and use Lemma~\ref{lem:integrals}. The constant gives $f(P)V_dr^{d}$. The terms $L$ and $T$ are odd and give zero. In $Q$ only the terms with $i=j$ remain, and
\[
  \int_{|h|\le r}\tfrac12Q(h)\,dh=\frac{\Delta f(P)\,V_d\,r^{d+2}}{2(d+2)} .
\]
The integral of $R$ is at most $(M_4d^{2}/24)\,d\,V_d\,r^{d+4}/(d+4)$ in absolute value. Dividing by $C\,r^{d}=f(P)V_dr^{d}$ gives the statement, with $K=M_4d^{3}/\{24(d+4)f(P)\}$.
\end{proof}

The next lemma puts the expansion in the form needed for the distribution of a neighbour's distance.

\begin{lemma}
\label{lem:ratio}
Let Assumption~\ref{ass:smooth} hold, and choose $\epsilon_1$ with $0<\epsilon_1\le\epsilon_0$ and $|a|\epsilon_1^{2}+K\epsilon_1^{4}\le\frac12$. Then for $0<r\le\epsilon\le\epsilon_1$,
\[
  F(r)=\Bigl(\frac r\epsilon\Bigr)^{d}
  \bigl\{1+a\,(r^{2}-\epsilon^{2})+\theta(r,\epsilon)\bigr\},
  \qquad |\theta(r,\epsilon)|\le K_1\,\epsilon^{4},
\]
where $K_1=a^{2}+|a|\epsilon_1^{2}c_2+2K+c_2$ and $c_2=K+2(|a|+K\epsilon_1^{2})^{2}$.
\end{lemma}

\begin{proof}
By Theorem~\ref{thm:ballmass},
\[
  F(r)=\frac{N(P,r)}{N(P,\epsilon)}
  =\Bigl(\frac r\epsilon\Bigr)^{d}\,\frac{1+ar^{2}+\rho(r)}{1+x},
  \qquad x=a\epsilon^{2}+\rho(\epsilon),
\]
and $|x|\le\epsilon^{2}(|a|+K\epsilon_1^{2})\le\frac12$. From the identity $1/(1+x)=1-x+x^{2}/(1+x)$ and $1+x\ge\frac12$,
\[
  \frac1{1+x}=1-a\epsilon^{2}+e,\qquad
  e=-\rho(\epsilon)+\frac{x^{2}}{1+x},\qquad
  |e|\le K\epsilon^{4}+2x^{2}\le c_2\,\epsilon^{4}.
\]
Multiplying out, $\{1+ar^{2}+\rho(r)\}\{1-a\epsilon^{2}+e\}=1+a(r^{2}-\epsilon^{2})+\theta$ with
\[
  \theta=-a^{2}r^{2}\epsilon^{2}+a\,r^{2}e
  +\rho(r)\,(1-a\epsilon^{2}+e)+e .
\]
We have $r\le\epsilon\le\epsilon_1$, $|\rho(r)|\le Kr^{4}\le K\epsilon^{4}$ and $0<1-a\epsilon^{2}+e=1/(1+x)\le2$. The four terms of $\theta$ are therefore bounded in absolute value by $a^{2}\epsilon^{4}$, $|a|\epsilon_1^{2}c_2\epsilon^{4}$, $2K\epsilon^{4}$ and $c_2\epsilon^{4}$.
\end{proof}

\begin{lemma}
\label{lem:meanU}
Let $f$ be bounded on $B_\epsilon(P)$, and continuous and positive at $P$. Then $0<R<\epsilon$ almost surely, $E(U)=\int_0^{\epsilon}F(r)\,r^{-1}\,dr$, and $0<E(U)<\infty$.
\end{lemma}

\begin{proof}
Since $f$ is positive near $P$, $N(P,r)>0$ for every $r>0$, so $F$ is well defined and $F(r)>0$ for $r>0$. Spheres have Lebesgue measure zero, so $N(P,\cdot)$ is continuous and $N(P,0)=0$. Hence $F$ is continuous with $F(0)=0$ and $F(\epsilon)=1$, which gives $0<R<\epsilon$ almost surely and $U>0$. Then $E(U)=\int_0^\infty P(U>u)\,du$. The event $U>u$ is the event $R<\epsilon e^{-u}$, which has probability $F(\epsilon e^{-u})$, and the substitution $r=\epsilon e^{-u}$, $du=-dr/r$, gives the formula. If $f\le M_0$ on the ball then $F(r)/r\le M_0V_dr^{d-1}/N(P,\epsilon)$, which is integrable on $(0,\epsilon]$, so $E(U)<\infty$. Since $F(r)>0$ for $r>0$, $E(U)>0$.
\end{proof}

\begin{proof}[Proof of Theorem~\ref{thm:limit}]
Under Assumption~\ref{ass:smooth} $f$ is continuous on the closed ball $B_{\epsilon}(P)$ and so bounded there, and Lemma~\ref{lem:meanU} applies. For each observation put $Z_i=1$ if $|X_i-P|\le\epsilon$ and $Z_i=0$ otherwise, and $W_i=Z_i\log(\epsilon/|X_i-P|)$. The pairs $(Z_i,W_i)$ are independent and identically distributed, $m=\sum_iZ_i$ and $S=\sum_iW_i$. We have $E(Z_i)=q=N(P,\epsilon)>0$. Given $Z_i=1$ the distance $|X_i-P|$ has distribution function $N(P,r)/q=F(r)$, so $E(W_i)=q\,E(U)$, which is finite and positive. By the strong law of large numbers $m/n\to q$ and $S/n\to q\,E(U)$ almost surely, so
\[
  \frac mS\to\frac{q}{q\,E(U)}=d_\infty(P,\epsilon)
\]
almost surely. Since $m\to\infty$ almost surely, $(m-1)/S=(m/S)(1-1/m)$ has the same limit. If $P=X_j$, the same argument applies to the other $n-1$ observations conditionally on $X_j$.
\end{proof}

\begin{proof}[Proof of Theorem~\ref{thm:bias}]
Let $\epsilon_1$ and $K_1$ be as in Lemma~\ref{lem:ratio}, put $c=2|a|/(d+2)+K_1\epsilon_1^{2}$, and let $\epsilon_2=\epsilon_1$ if $c\,\epsilon_1^{2}\le\frac12$ and $\epsilon_2=(2c)^{-1/2}$ otherwise, so that $\epsilon_2\le\epsilon_1$ and $c\,\epsilon_2^{2}\le\frac12$. Take $0<\epsilon\le\epsilon_2$. By Lemmas~\ref{lem:meanU} and \ref{lem:ratio},
\[
  E(U)=\int_0^{\epsilon}\Bigl(\frac r\epsilon\Bigr)^{d}
  \bigl\{1+a\,r^{2}-a\,\epsilon^{2}+\theta(r,\epsilon)\bigr\}\frac{dr}{r}.
\]
Since $\int_0^{\epsilon}(r/\epsilon)^{d}r^{-1}dr=1/d$ and $\int_0^{\epsilon}(r/\epsilon)^{d}r\,dr=\epsilon^{2}/(d+2)$,
\[
  E(U)=\frac1d+a\,\epsilon^{2}\Bigl(\frac1{d+2}-\frac1d\Bigr)+\bar\theta
  =\frac1d-\frac{2a\,\epsilon^{2}}{d(d+2)}+\bar\theta,
\]
where $\bar\theta=\int_0^{\epsilon}(r/\epsilon)^{d}\theta(r,\epsilon)\,r^{-1}dr$ satisfies $|\bar\theta|\le K_1\epsilon^{4}/d$. Write $E(U)=(1-y)/d$ with $y=2a\epsilon^{2}/(d+2)-d\,\bar\theta$. Then
\[
  |y|\le\frac{2|a|}{d+2}\,\epsilon^{2}+K_1\epsilon^{4}\le c\,\epsilon^{2}
  \le\tfrac12 .
\]
From the identity $1/(1-y)=1+y+y^{2}/(1-y)$,
\[
  d_\infty(P,\epsilon)=\frac{d}{1-y}
  =d+\frac{2ad}{d+2}\,\epsilon^{2}-d^{2}\bar\theta+\frac{d\,y^{2}}{1-y}.
\]
The second term is $\beta(P)\epsilon^{2}$. The last two terms form
$\lambda(P,\epsilon)$, and since $1-y\ge\frac12$,
\[
  |\lambda(P,\epsilon)|\le d\,K_1\epsilon^{4}+2d\,c^{2}\epsilon^{4}
  =K_2\,\epsilon^{4},\qquad K_2=d\,K_1+2d\,c^{2}.
\]
The constants $\epsilon_2$ and $K_2$ are determined by $d$, $a$, $K$ and $\epsilon_1$, and $\epsilon_1$ can be chosen as a function of $a$, $K$ and $\epsilon_0$. They therefore depend only on $d$, $f(P)$, $\Delta f(P)$, $M_4$ and $\epsilon_0$.
\end{proof}

\subsection{Results of Section~\ref{sec:averaging}}

Theorem~\ref{thm:avgbias} follows from Theorem~\ref{thm:bias} once the constants there are bounded over the set $A$.

\begin{lemma}
\label{lem:uniform}
Under Assumption~\ref{ass:compact} there are $\epsilon_3>0$ and $K_3<\infty$ such that, for every $P\in A$ and $0<\epsilon\le\epsilon_3$,
\[
  d_\infty(P,\epsilon)=d+\beta(P)\,\epsilon^{2}+\lambda(P,\epsilon),
  \qquad |\lambda(P,\epsilon)|\le K_3\,\epsilon^{4}.
\]
\end{lemma}

\begin{proof}
Let $G$ be the open set of Assumption~\ref{ass:compact}, and for $\delta>0$ let $A_\delta$ be the set of points within distance $\delta$ of $A$, which is compact. Since $A$ is compact and $G$ is open, $\delta$ can be chosen so that $A_\delta\subset G$. The fourth-order partial derivatives of $f$ are continuous on $A_\delta$ and so bounded there by some $M_4$. On $A$ the functions $f$ and $\Delta f$ are continuous and $f$ is positive, so $f\ge f_0$ and $|\Delta f|\le L$ on $A$ for some $f_0>0$ and $L<\infty$. For every $P\in A$ the ball $B_\delta(P)$ lies in $A_\delta$. Hence Assumption~\ref{ass:smooth} holds at every $P\in A$ with $\epsilon_0=\delta$ and the same $M_4$, and for all $P\in A$
\[
  |a(P)|\le\bar a=\frac{L}{2(d+2)f_0},\qquad
  K(P)\le\bar K=\frac{M_4\,d^{3}}{24(d+4)f_0},
\]
where $K(P)$ denotes the constant $K$ of Theorem~\ref{thm:ballmass} at the point $P$.

Choose $\epsilon_1\le\delta$ with $\bar a\epsilon_1^{2}+\bar K\epsilon_1^{4}\le\frac12$, and put
\[
  \bar c_2=\bar K+2(\bar a+\bar K\epsilon_1^{2})^{2},\quad
  \bar K_1=\bar a^{2}+\bar a\,\epsilon_1^{2}\bar c_2+2\bar K+\bar c_2,\quad
  \bar c=\frac{2\bar a}{d+2}+\bar K_1\epsilon_1^{2}.
\]
Let $\epsilon_3=\epsilon_1$ if $\bar c\,\epsilon_1^{2}\le\frac12$ and $\epsilon_3=(2\bar c)^{-1/2}$ otherwise, and $K_3=d\,\bar K_1+2d\,\bar c^{2}$. Fix $P\in A$. The condition of Lemma~\ref{lem:ratio} holds at $P$ with this $\epsilon_1$, because $|a(P)|\epsilon_1^{2}+K(P)\epsilon_1^{4} \le\bar a\epsilon_1^{2}+\bar K\epsilon_1^{4}$. In the proofs of Lemma~\ref{lem:ratio} and Theorem~\ref{thm:bias} the quantities $a$ and $K$ enter the estimates only through $|a|$ and $K$, and each estimate is non-decreasing in both. The estimates therefore remain true when $|a|$ and $K$ are replaced by $\bar a$ and $\bar K$, which gives $|\theta(r,\epsilon)|\le\bar K_1\epsilon^{4}$, then $|y|\le\bar c\,\epsilon^{2}\le\frac12$ for $\epsilon\le\epsilon_3$, and finally $|\lambda(P,\epsilon)|\le K_3\epsilon^{4}$. The coefficient of $\epsilon^{2}$ is $\beta(P)$ exactly, as in the proof of
Theorem~\ref{thm:bias}.
\end{proof}

\begin{proof}[Proof of Theorem~\ref{thm:avgbias}]
Fix $\epsilon\le\epsilon_3$. For each $r$ the function $P\mapsto N(P,r)$ is continuous, so $d_\infty(\cdot,\epsilon)$ is a measurable function on $A$, and $\beta$ is continuous on $A$. By Lemma~\ref{lem:uniform}, $|d_\infty(P,\epsilon)-d|\le\bar\beta\,\epsilon^{2}+K_3\epsilon^{4}$ on $A$, where $\bar\beta$ is the maximum of $|\beta|$ on $A$. The three functions $d_\infty(\cdot,\epsilon)$, $\beta$ and $\lambda(\cdot,\epsilon)$ are therefore bounded and measurable on $A$, and since $P(X\in A)>0$ their conditional expectations given $X\in A$ exist. Taking the conditional expectation in Lemma~\ref{lem:uniform},
\[
  D_A(\epsilon)=d+\bar\beta_A\,\epsilon^{2}+\bar\lambda(\epsilon),\qquad
  \bar\lambda(\epsilon)=E\{\lambda(X,\epsilon)\mid X\in A\},
\]
and $|\bar\lambda(\epsilon)|\le K_3\epsilon^{4}$ because the bound on $\lambda$ holds at every point of $A$.
\end{proof}

\begin{proof}[Proof of Proposition~\ref{prop:lln}]
For $x\in A$ and an observation $X$, let $Z(x)=\mathbf 1\{|X-x|\le\epsilon\}$ and $W(x)=Z(x)\log(\epsilon/|X-x|)$, and let $q(x)=E\,Z(x)=N(x,\epsilon)$ and $\omega(x)=E\,W(x)$. Since $P\{W(x)>u\}=N(x,\epsilon e^{-u})$ for $u\ge0$, the substitution $r=\epsilon e^{-u}$ gives $\omega(x)=\int_0^{\epsilon}N(x,r)\,r^{-1}\,dr$, as in Lemma~\ref{lem:meanU}, and $d_\infty(x,\epsilon)=q(x)/\omega(x)$. Write $\nu=n-1$.

\emph{Step 1: bounds that hold at every point of $A$.} Let $\delta$, $A_\delta$ and $f_0$ be as in the proof of Lemma~\ref{lem:uniform}. Since $\epsilon\le\epsilon_3\le\delta$, every ball $B_\epsilon(x)$ with $x\in A$ lies in the compact set $A_\delta$, on which $f$ is continuous. Let $M_0=\max_{A_\delta}f$. Since $f$ is uniformly continuous on $A_\delta$, there is $r_*\in(0,\epsilon]$ such that $|f(y)-f(x)|\le f_0/2$ whenever $x\in A$ and $|y-x|\le r_*$. Hence, for every $x\in A$,
\[
  N(x,r)\ge\tfrac12f_0V_dr^{d}\quad(0<r\le r_*),\qquad
  N(x,r)\le M_0V_dr^{d}\quad(0<r\le\epsilon).
\]
The first inequality gives $q(x)\ge q_0:=\tfrac12f_0V_dr_*^{d}$ and $\omega(x)\ge\int_0^{r_*}\tfrac12f_0V_dr^{d-1}\,dr=q_0/d=:\omega_0$. Since $q(x)\le1$, it follows that $d_\infty(x,\epsilon)\le1/\omega_0$. The second inequality gives $P\{W(x)>u\}\le M_0V_d\epsilon^{d}e^{-du}$, and therefore
\[
  E\,W(x)^{4}=\int_0^{\infty}4u^{3}P\{W(x)>u\}\,du
  \le4M_0V_d\epsilon^{d}\int_0^{\infty}u^{3}e^{-du}\,du
  =\frac{24M_0V_d\epsilon^{d}}{d^{4}}=:c_W .
\]

\emph{Step 2: one point.} Let $\xi_1,\dots,\xi_\nu$ be independent with mean zero and $E\,\xi_i^{4}\le c_0$. In the expansion of the fourth power of their sum, the only terms with non-zero expectation are $\xi_i^{4}$ and $\xi_i^{2}\xi_{i'}^{2}$ with $i\ne i'$, so
\[
  E\Bigl(\sum_i\xi_i\Bigr)^{4}
  =\sum_iE\,\xi_i^{4}+3\sum_{i\ne i'}E\,\xi_i^{2}\,E\,\xi_{i'}^{2}
  \le\nu c_0+3\nu(\nu-1)c_0\le3\nu^{2}c_0,
\]
where $E\,\xi_i^{2}\le c_0^{1/2}$ was used. Markov's inequality then gives $P(|\sum_i\xi_i|>\nu\gamma)\le3c_0/(\nu^{2}\gamma^{4})$ for $\gamma>0$. Now fix $x\in A$ and let $m$ and $S$ be computed at $x$ from $\nu$ observations. We have $E\{Z(x)-q(x)\}^{4}\le1$, and $E\{W(x)-\omega(x)\}^{4}\le8\{E\,W(x)^{4}+\omega(x)^{4}\}\le16c_W$, because $\omega(x)^{4}\le E\,W(x)^{4}$. Hence
\[
  P\Bigl(\Bigl|\frac m\nu-q(x)\Bigr|>\gamma\Bigr)
  \le\frac{3}{\nu^{2}\gamma^{4}},
  \qquad
  P\Bigl(\Bigl|\frac S\nu-\omega(x)\Bigr|>\gamma\Bigr)
  \le\frac{48c_W}{\nu^{2}\gamma^{4}},
\]
and neither bound depends on $x$.

\emph{Step 3: all observations in $A$ at once.} Let $\mathcal E_j$ be the event that $X_j\in A$ and either $|m_j/\nu-q(X_j)|>\gamma$ or $|S_j/\nu-\omega(X_j)|>\gamma$. The observations other than $X_j$ are independent of $X_j$ and have density $f$, so Step~2 applies given $X_j=x$, and
\[
  P(\mathcal E_j)=\int_AP(\mathcal E_j\mid X_j=x)\,f(x)\,dx
  \le\frac{3+48c_W}{\nu^{2}\gamma^{4}} .
\]
Let $\Omega_n$ be the event that no $\mathcal E_j$ occurs. Then $P(\Omega_n^{c})\le n(3+48c_W)/\{(n-1)^{2}\gamma^{4}\}\to0$.

\emph{Step 4: on $\Omega_n$ every local estimate is close to its limit.} Let $\gamma\le\omega_0/2$. On $\Omega_n$, every $j$ with $X_j\in A$ has $S_j/\nu\ge\omega(X_j)-\gamma\ge\omega_0/2$, so $S_j>0$, and
\[
  \Bigl|\frac{m_j-1}{S_j}-\frac{q(X_j)}{\omega(X_j)}\Bigr|
  \le\frac{|m_j/\nu-1/\nu-q(X_j)|}{S_j/\nu}
  +\frac{q(X_j)\,|\omega(X_j)-S_j/\nu|}{(S_j/\nu)\,\omega(X_j)}
  \le\frac{2(\gamma+1/\nu)}{\omega_0}+\frac{2\gamma}{\omega_0^{2}} .
\]
Consequently, on $\Omega_n\cap\{n_A\ge1\}$ the same bound holds for $|\bar d_A(\epsilon)-\tilde d_n|$, where $\tilde d_n=n_A^{-1}\sum_{j:X_j\in A}d_\infty(X_j,\epsilon)$.

\emph{Step 5: conclusion.} The variables $d_\infty(X_j,\epsilon)\mathbf 1\{X_j\in A\}$ are independent, identically distributed and bounded by $1/\omega_0$. By the strong law of large numbers applied to them and to $\mathbf 1\{X_j\in A\}$,
\[
  \tilde d_n
  =\frac{n^{-1}\sum_jd_\infty(X_j,\epsilon)\mathbf 1\{X_j\in A\}}{n_A/n}
  \longrightarrow
  \frac{E[d_\infty(X,\epsilon)\mathbf 1\{X\in A\}]}{P(X\in A)}
  =D_A(\epsilon)
\]
almost surely, since $P(X\in A)>0$. Given $\zeta>0$, choose $\gamma\le\omega_0/2$ with $2\gamma/\omega_0+2\gamma/\omega_0^{2}\le\zeta/4$. For $n$ so large that $2/(\nu\omega_0)\le\zeta/4$,
\[
  P\{|\bar d_A(\epsilon)-D_A(\epsilon)|>\zeta\}
  \le P(\Omega_n^{c})+P(n_A=0)+P\{|\tilde d_n-D_A(\epsilon)|>\zeta/2\},
\]
and each of the three terms tends to zero.
\end{proof}

\subsection{Results of Section~\ref{sec:correction}}

In this subsection $K$ denotes the number of radii, as in Section~\ref{sec:correction}. The constant $K$ of Theorem~\ref{thm:ballmass} does not appear.

\begin{proof}[Proof of Lemma~\ref{lem:weights}] The radii are distinct and $K\ge2$, so $S_{xx}>0$. Since $\sum_k(x_k-\bar x)=0$,
\[
  \hat b=\frac{1}{S_{xx}}\sum_k(x_k-\bar x)\,y_k,
  \qquad
  \hat d_0=\bar y-\hat b\,\bar x
  =\sum_k\Bigl\{\frac1K-\frac{\bar x\,(x_k-\bar x)}{S_{xx}}\Bigr\}y_k ,
\]
which is the first statement. For the identities, use $\sum_k(x_k-\bar x)=0$ and $\sum_k(x_k-\bar x)x_k=S_{xx}$:
\begin{align*}
  \sum_k w_k&=1-\frac{\bar x}{S_{xx}}\sum_k(x_k-\bar x)=1,\\
  \sum_k w_kx_k&=\bar x-\frac{\bar x}{S_{xx}}\sum_k(x_k-\bar x)x_k
  =\bar x-\bar x=0,\\
  \sum_k w_k^{2}&=\frac1K-\frac{2\bar x}{K S_{xx}}\sum_k(x_k-\bar x)
  +\frac{\bar x^{2}}{S_{xx}^{2}}\sum_k(x_k-\bar x)^{2}
  =\frac1K+\frac{\bar x^{2}}{S_{xx}} .
\end{align*}
For $K=2$, $\bar x=(x_1+x_2)/2$ and $S_{xx}=(x_2-x_1)^{2}/2$ give $w_1=x_2/(x_2-x_1)$ and $w_2=-x_1/(x_2-x_1)$, so that $\hat d_0=(x_2y_1-x_1y_2)/(x_2-x_1)$.
\end{proof}

\begin{proof}[Proof of Theorem~\ref{thm:correction}]
(a) Since $\epsilon_k\le\epsilon_K\le\epsilon_3$ for every $k$, Theorem~\ref{thm:avgbias} gives $D_A(\epsilon_k)=d+\bar\beta_A\,x_k+\bar\lambda(\epsilon_k)$. Multiply by $w_k$, sum over $k$ and use the first two identities of
Lemma~\ref{lem:weights}:
\[
  \sum_k w_k\,D_A(\epsilon_k)
  =d\sum_k w_k+\bar\beta_A\sum_k w_kx_k+\sum_k w_k\bar\lambda(\epsilon_k)
  =d+\sum_k w_k\bar\lambda(\epsilon_k),
\]
and $|\sum_k w_k\bar\lambda(\epsilon_k)|\le K_3\sum_k|w_k|\epsilon_k^{4}$.

(b) Since $\epsilon_k\le\epsilon_3$, Proposition~\ref{prop:lln} gives $y_k\to D_A(\epsilon_k)$ in probability for each $k$. The radii are fixed, so the weights are constants, and $\hat d_0=\sum_k w_ky_k$ is a linear combination of a fixed number of sequences that converge in probability. Its limit is $\sum_k w_kD_A(\epsilon_k)$. The limit of $y_1$ is $D_A(\epsilon_1)=d+\bar\beta_A\epsilon_1^{2}+\bar\lambda(\epsilon_1)$ with $|\bar\lambda(\epsilon_1)|\le K_3\epsilon_1^{4}$.

(c) With $\epsilon_k=c_kh$ we have $x_k=g_kh^{2}$, where $g_k=c_k^{2}$. Write $\bar g=K^{-1}\sum_kg_k$ and $S_{gg}=\sum_k(g_k-\bar g)^{2}$. Then $\bar x=\bar g\,h^{2}$, $x_k-\bar x=(g_k-\bar g)h^{2}$ and $S_{xx}=S_{gg}h^{4}$, so
\[
  w_k=\frac1K-\frac{\bar g\,(g_k-\bar g)}{S_{gg}},
\]
which does not involve $h$. For $c_Kh\le\epsilon_3$, part (a) bounds the
error of the limit of $\hat d_0$ by $K_3\sum_k|w_k|c_k^{4}h^{4}$, and by (b) the limit of $y_1$ is $d+\bar\beta_Ac_1^{2}h^{2}+\bar\lambda(c_1h)$ with $|\bar\lambda(c_1h)|\le K_3c_1^{4}h^{4}$.

(d) Here $\hat d_0=\sum_kw_kD_A(\epsilon_k)+\sum_kw_k\eta_k$, and the first sum is a constant. Since the $\eta_k$ are uncorrelated with variance $\sigma^{2}$, $\operatorname{var}(\hat d_0)=\sigma^{2}\sum_kw_k^{2}$, and the third identity of Lemma~\ref{lem:weights} gives the result.
\end{proof}

\begin{proof}[Proof of Corollary~\ref{cor:scale}]
Multiply every observation by $s>0$. All distances between observations are multiplied by $s$, and by hypothesis so is each radius. The condition $|X_i-X_j|\le\epsilon_k$ and the ratio $\epsilon_k/|X_i-X_j|$ are unchanged, so $m_j(\epsilon_k)$ and $S_j(\epsilon_k)$ are unchanged for all $j$ and $k$. Hence the set $J$ and each $y_k$ are unchanged. Each $x_k$ is multiplied by $s^{2}$, so $\bar x$ is multiplied by $s^{2}$ and $S_{xx}$ by $s^{4}$, and the weights $w_k=1/K-\bar x(x_k-\bar x)/S_{xx}$ are unchanged. Therefore $\hat d_0=\sum_kw_ky_k$ is unchanged.
\end{proof}

\subsection{A flat boundary}
\label{app:boundary}

Let the support be the half-space $\{x_d\ge0\}$, let the density be constant near $P$, and let $P$ be at distance $\delta\ge0$ from the boundary. The part of $B_r(P)$ inside the support is the whole ball for $r\le\delta$ and a ball with a cap removed for $r>\delta$, and by scaling its volume is $r^{d}v(\delta/r)$, where $v$ is constant on $[1,\infty)$. Hence, with $t=\delta/\epsilon$ and the substitution $r=\epsilon s$,
\[
  E(U)=\int_0^{\epsilon}\frac{F(r)}{r}\,dr
  =\int_0^{1}s^{d-1}\,\frac{v(t/s)}{v(t)}\,ds ,
\]
so $d_\infty(P,\epsilon)$ depends on $\delta$ and $\epsilon$ only through $t$. For $t=0$ and for $t\ge1$ the function $v$ is constant on the range of integration and $d_\infty=d$. For $0<t<1$ the bias is the same at every $\epsilon$. For $d=2$, $v(u)=\pi-\arccos u+u(1-u^{2})^{1/2}$ on $[0,1]$, and numerical integration gives $d_\infty-2=-0.175$, $-0.268$, $-0.239$ and $-0.116$ at $t=0.1$, $0.25$, $0.5$ and $0.75$.

\section{Proofs for curved supports}
\label{app:curved}

Throughout this appendix $P\in M$ is fixed and Assumption~\ref{ass:sheet} holds. Coordinates in $\mathbb{R}^{p}$ are chosen so that $P$ is the origin and the tangent space of $M$ at $P$ is $\mathbb{R}^{d}\times\{0\}$. A rotation and a translation do not change distances. By the assumption, the part of $M$ inside $B_{r_0}(P)$ is the set of points $(x,\varphi(x))$ in that ball, where $\varphi$ is a $C^{4}$ function with values in $\mathbb{R}^{p-d}$, defined on an open set that contains the closed ball of radius $r_0$ of $\mathbb{R}^{d}$, with $\varphi(0)=0$ and $D\varphi(0)=0$. We write $g(x)=f(x,\varphi(x))$ for the density in these coordinates, so that $g(0)=f(P)$. The second fundamental form at $P$ is $B(u,v)=D^{2}\varphi(0)[u,v]$, we write $C(u,v,w)=D^{3}\varphi(0)[u,v,w]$, and for a unit vector $\theta\in\mathbb{R}^{d}$ we put $b(\theta)=|B(\theta,\theta)|$. A term written $O(\rho^{k})$ is bounded in absolute value by a constant times $\rho^{k}$, where the constant depends only on $d$, $p$ and the bounds in Assumption~\ref{ass:sheet}, and not on $\theta$.

\subsection{Three expansions}

\begin{lemma}
\label{lem:region}
There is $r_1\in(0,r_0]$, depending only on the bounds in Assumption~\ref{ass:sheet}, such that for $0<r\le r_1$ and every unit vector $\theta$ the set of $\rho\in[0,r_0]$ for which the point $(\rho\theta,\varphi(\rho\theta))$ lies in $B_r(P)$ is an interval $[0,R(\theta,r)]$, and
\[
  R(\theta,r)=r-\tfrac18\,b(\theta)^{2}r^{3}+c(\theta)\,r^{4}+O(r^{5}),
  \qquad c(-\theta)=-c(\theta).
\]
\end{lemma}

\begin{proof}
By Taylor's theorem,
$\varphi(\rho\theta)=\frac12\rho^{2}B(\theta,\theta) +\frac16\rho^{3}C(\theta,\theta,\theta)+O(\rho^{4})$. The squared distance of $(\rho\theta,\varphi(\rho\theta))$ from $P$ is therefore
\[
  \psi(\rho)=\rho^{2}+|\varphi(\rho\theta)|^{2}
  =\rho^{2}+\tfrac14\,b(\theta)^{2}\rho^{4}+q(\theta)\,\rho^{5}+O(\rho^{6}),
\]
with $q(\theta)=\frac16\langle B(\theta,\theta),C(\theta,\theta,\theta)\rangle$. Since $B(\theta,\theta)$ is even in $\theta$ and $C(\theta,\theta,\theta)$ is odd, $q$ is odd. Because $|\varphi(\rho\theta)|=O(\rho^{2})$ and $|\partial_\rho\varphi(\rho\theta)|=O(\rho)$, the derivative of $\psi$ is $2\rho+O(\rho^{3})$, which is positive on $(0,r_1]$ if $r_1$ is small enough. So $\psi$ is increasing on $[0,r_1]$ with $\psi(0)=0$ and $\psi(r_1)\ge r_1^{2}\ge r^{2}$, and for $\rho>r_1$ we have $\psi(\rho)\ge\rho^{2}>r^{2}$. Hence the set in question is $[0,R]$ with $\psi(R)=r^{2}$. Since $\psi$ is continuous in $\rho$ and $\theta$ and increasing in $\rho$, $R$ is a continuous function of $\theta$. From $R^{2}\le\psi(R)=r^{2}$ and $r^{2}=\psi(R)\le R^{2}\{1+O(R^{2})\}$ we get $R=r\{1+O(r^{2})\}$. Inserting this in the terms of order four and five of $R^{2}=r^{2}-\frac14b^{2}R^{4}-qR^{5}+O(R^{6})$ gives
\[
  R^{2}=r^{2}\bigl\{1-\tfrac14b^{2}r^{2}-q\,r^{3}+O(r^{4})\bigr\}.
\]
Taking the square root gives the statement with $c=-q/2$, which is odd.
\end{proof}

\begin{lemma}
\label{lem:volume}
In the coordinates $x$ the volume measure of $M$ has density
\[
  J(x)=\bigl[\det\{I+D\varphi(x)^{\top}D\varphi(x)\}\bigr]^{1/2}
  =1+\tfrac12\sum_{i=1}^{d}|B(x,e_i)|^{2}+j_3(x)+O(|x|^{4}),
\]
where $e_1,\dots,e_d$ is the standard basis and $j_3$ is a homogeneous
polynomial of degree three.
\end{lemma}

\begin{proof}
The first equality is the area formula for a graph. Since $D\varphi(x)e_i=B(x,e_i)+\frac12C(x,x,e_i)+O(|x|^{3})$, the matrix $A=D\varphi^{\top}D\varphi$ has entries of order $|x|^{2}$, so $\det(I+A)=1+\operatorname{tr}A+O(|x|^{4})$ and $J=1+\frac12\operatorname{tr}A+O(|x|^{4})$. Finally
\[
  \operatorname{tr}A=\sum_i|D\varphi(x)e_i|^{2}
  =\sum_i|B(x,e_i)|^{2}+\sum_i\langle B(x,e_i),C(x,x,e_i)\rangle+O(|x|^{4}).
\]
The second sum is homogeneous of degree three, and $j_3$ is half of it.
\end{proof}

By Taylor's theorem
$g(x)=g(0)+\nabla g(0)\cdot x+\frac12x^{\top}\nabla^{2}g(0)\,x+g_3(x)+O(|x|^{4})$ with $g_3$ homogeneous of degree three. Multiplying by the expansion of Lemma~\ref{lem:volume},
\begin{equation}
  g(x)J(x)=g(0)+\ell(x)+Q(x)+t(x)+O(|x|^{4}),
  \label{eq:product}
\end{equation}
where $\ell(x)=\nabla g(0)\cdot x$,
\[
  Q(x)=\tfrac12\,x^{\top}\nabla^{2}g(0)\,x
  +\tfrac12\,g(0)\sum_{i}|B(x,e_i)|^{2},
\]
and $t$ is homogeneous of degree three. The functions $\ell$ and $t$ are odd, and $Q$ is even.

\begin{lemma}
\label{lem:moments}
Let $d\theta$ be the surface measure of the unit sphere $S^{d-1}\subset\mathbb{R}^{d}$, whose total mass is $d\,V_d$. Then the integral of an odd function over $S^{d-1}$ is zero, and
\begin{gather*}
  \int\theta_i\theta_j\,d\theta=V_d\,\delta_{ij},\qquad
  \int\theta_i\theta_j\theta_k\theta_l\,d\theta
  =\frac{V_d}{d+2}\bigl(\delta_{ij}\delta_{kl}+\delta_{ik}\delta_{jl}
  +\delta_{il}\delta_{jk}\bigr).
\end{gather*}
Consequently
\begin{gather*}
  \int\theta^{\top}\nabla^{2}g(0)\,\theta\,d\theta=V_d\sum_i\partial_{ii}g(0),
  \qquad
  \int\sum_i|B(\theta,e_i)|^{2}\,d\theta=V_d\,|B|^{2},\\
  \int b(\theta)^{2}\,d\theta=\frac{V_d}{d+2}\bigl(|H|^{2}+2|B|^{2}\bigr).
\end{gather*}
\end{lemma}

\begin{proof}
The first statement follows from the change of variable $\theta\mapsto-\theta$. For the moments, let $Z$ be a standard Gaussian vector in $\mathbb{R}^{d}$. Then $Z/|Z|$ is uniformly distributed on the sphere and independent of $|Z|$, and $E|Z|^{2}=d$, $E|Z|^{4}=d(d+2)$. Since $E(Z_iZ_j)=\delta_{ij}$ and $E(Z_iZ_jZ_kZ_l)=\delta_{ij}\delta_{kl}+\delta_{ik}\delta_{jl} +\delta_{il}\delta_{jk}$, dividing by $d$ and by $d(d+2)$ gives the moments of the uniform distribution, and multiplying by $d\,V_d$ gives the two formulas. The first two consequences follow from the second moments, using $\sum_i|B(\theta,e_i)|^{2}=\sum_{i,j,k}\langle B_{ij},B_{ik}\rangle \theta_j\theta_k$. For the third, $b(\theta)^{2}=\sum_{i,j,k,l}\langle B_{ij},B_{kl}\rangle \theta_i\theta_j\theta_k\theta_l$, and the three pairings give $|H|^{2}$, $|B|^{2}$ and $|B|^{2}$.
\end{proof}

\subsection{Proof of Theorem~\ref{thm:curved}}

Let $0<r\le r_1$. Every point of $M$ in $B_r(P)$ is of the form $(x,\varphi(x))$ with $|x|\le r$, and by Lemma~\ref{lem:region} these are the points with $x=\rho\theta$ and $0\le\rho\le R(\theta,r)$. By Lemma~\ref{lem:volume}, in polar coordinates,
\[
  N(P,r)=\int_{S^{d-1}}\int_0^{R(\theta,r)}
  g(\rho\theta)\,J(\rho\theta)\,\rho^{d-1}\,d\rho\,d\theta .
\]
Insert \eqref{eq:product} and use the homogeneity of $\ell$, $Q$ and $t$. The inner integral is
\[
  g(0)\frac{R^{d}}{d}+\ell(\theta)\frac{R^{d+1}}{d+1}
  +Q(\theta)\frac{R^{d+2}}{d+2}+t(\theta)\frac{R^{d+3}}{d+3}+O(r^{d+4}).
\]
By Lemma~\ref{lem:region},
\begin{gather*}
  R^{d}=r^{d}\bigl\{1-\tfrac d8\,b^{2}r^{2}+d\,c\,r^{3}+O(r^{4})\bigr\},
  \qquad
  R^{d+1}=r^{d+1}\bigl\{1-\tfrac{d+1}{8}\,b^{2}r^{2}+O(r^{3})\bigr\},\\
  R^{d+2}=r^{d+2}\{1+O(r^{2})\},\qquad R^{d+3}=r^{d+3}\{1+O(r^{2})\}.
\end{gather*}
Collecting powers of $r$, the inner integral equals
\begin{multline*}
  \frac{g(0)}{d}\,r^{d}+\frac{\ell(\theta)}{d+1}\,r^{d+1}
  +\Bigl\{\frac{Q(\theta)}{d+2}-\frac{g(0)}{8}\,b(\theta)^{2}\Bigr\}r^{d+2}\\
  +\Bigl\{g(0)\,c(\theta)-\frac{\ell(\theta)\,b(\theta)^{2}}{8}
  +\frac{t(\theta)}{d+3}\Bigr\}r^{d+3}+O(r^{d+4}).
\end{multline*}
The functions $\ell$, $c$ and $t$ are odd in $\theta$ and $b^{2}$ is even, so the coefficients of $r^{d+1}$ and $r^{d+3}$ are odd and their integrals over the sphere vanish. The first term integrates to $g(0)V_dr^{d}$. For the coefficient of $r^{d+2}$, Lemma~\ref{lem:moments} gives
\[
  \int Q\,d\theta=\tfrac12V_d\sum_i\partial_{ii}g(0)+\tfrac12g(0)V_d|B|^{2},
\]
and so the integral of that coefficient is
\[
  \frac{V_d}{d+2}\Bigl\{\frac{\sum_i\partial_{ii}g(0)}{2}
  +\frac{g(0)|B|^{2}}{2}-\frac{g(0)(|H|^{2}+2|B|^{2})}{8}\Bigr\}
  =\frac{V_d}{d+2}\Bigl\{\frac{\sum_i\partial_{ii}g(0)}{2}
  +\frac{g(0)(2|B|^{2}-|H|^{2})}{8}\Bigr\}.
\]
Dividing by $g(0)V_dr^{d}$ gives the expansion with
\[
  a_M(P)=\frac{\sum_i\partial_{ii}g(0)}{2(d+2)\,g(0)}
  +\frac{2|B|^{2}-|H|^{2}}{8(d+2)},
\]
and a remainder bounded by $K_Mr^{4}$, where $K_M$ depends only on $d$, $p$, the bounds in Assumption~\ref{ass:sheet} and $1/f(P)$.

It remains to identify $\sum_i\partial_{ii}g(0)$. In the coordinates $x$ the metric of $M$ is $G_{ij}(x)=\delta_{ij}+\langle\partial_i\varphi(x),\partial_j\varphi(x)\rangle =\delta_{ij}+O(|x|^{2})$, so at $x=0$ the metric is the identity and its first derivatives vanish. The Laplace--Beltrami operator at $P$ therefore reduces to $\sum_i\partial_{ii}$, that is, $\Delta_Mf(P)=\sum_i\partial_{ii}g(0)$, and $g(0)=f(P)$. \qed

\subsection{Proofs of Corollaries~\ref{cor:curvedbias} and
\ref{cor:curvedcorr}}

\begin{proof}[Proof of Corollary~\ref{cor:curvedbias}]
The statements are those of Theorems~\ref{thm:limit} and \ref{thm:bias} with $r_1$ in place of $\epsilon_0$ and $a_M$ in place of $a$. We check that their proofs apply.

Lemma~\ref{lem:neighbours} holds for any distribution of the observations, so given their number the distances of the observations in $B_\epsilon(P)$ are independent with distribution function $F(r)=N(P,r)/N(P,\epsilon)$. Theorem~\ref{thm:curved} has the form of Theorem~\ref{thm:ballmass}, with $a_M$, $K_M$ and $r_1$ in place of $a$, $K$ and $\epsilon_0$. Lemma~\ref{lem:ratio} uses nothing else, and holds with these constants and some $\epsilon_1\le r_1$ for which $|a_M|\epsilon_1^{2}+K_M\epsilon_1^{4}\le\frac12$.

For Lemma~\ref{lem:meanU}, let $\epsilon\le r_1$. For $r\le r_1$ the points of $M$ at distance exactly $r$ from $P$ form the graph over the set $\{R(\theta,r)\theta\}$, which has volume zero, so $F$ is continuous on $[0,\epsilon]$. For $r\le\epsilon_1$, Theorem~\ref{thm:curved} gives $\frac12f(P)V_dr^{d}\le N(P,r)\le\frac32f(P)V_dr^{d}$, so $F(0)=0$, $F(r)>0$ for $r>0$, and $F(r)/r$ is bounded by a constant times $r^{d-1}$ near zero. For $\epsilon_1\le r\le\epsilon$, $F(r)/r\le1/\epsilon_1$. Hence the conclusions of Lemma~\ref{lem:meanU} hold. With these two lemmas the proofs of Theorems~\ref{thm:limit} and \ref{thm:bias} apply without change and give the statements with $\beta_M=2d\,a_M/(d+2)$.
\end{proof}

\begin{proof}[Proof of Corollary~\ref{cor:curvedcorr}]
By hypothesis the bounds of Assumption~\ref{ass:sheet}, including $r_0$, are the same at every point of $A$, and $f\ge f_0>0$ on $A$. Let $M_2$ be a common bound for the derivatives of $\varphi$ of order two and of $g$ of order two at the points of $A$. Then $|\Delta_Mf(P)|\le d\,M_2$ and $|B|^{2}$ and $|H|^{2}$ are at most $d^{2}(p-d)M_2^{2}$, so
\[
    |a_M(P)|\le\frac{d\,M_2}{2(d+2)f_0}+\frac{d^{2}(p-d)M_2^{2}}{4(d+2)}
\]
for all $P\in A$. The constants $r_1$ and $K_M$ of Theorem~\ref{thm:curved} depend only on $d$, $p$, the bounds in Assumption~\ref{ass:sheet} and $1/f(P)\le1/f_0$. So one $r_1$, one $K_M$ and one bound on $|a_M|$ serve for all $P\in A$, and the argument of Lemma~\ref{lem:uniform} gives $\epsilon_3$ and $K_3$ with $|\lambda(P,\epsilon)|\le K_3\epsilon^{4}$ for all $P\in A$ and $\epsilon\le\epsilon_3$. The function $\beta_M$ is continuous on $A$, because $\Delta_Mf$, $|B|^{2}$ and $|H|^{2}$ are continuous functions of the point, and $d_\infty(\cdot,\epsilon)$ is measurable because $N(\cdot,r)$ is. Both are bounded on $A$ by the bound on $\lambda$, and $P(X\in A)>0$. Taking the conditional expectation as in the proof of Theorem~\ref{thm:avgbias} gives that theorem with $\bar\beta_A=E\{\beta_M(X)\mid X\in A\}$. In the proof of Proposition~\ref{prop:lln} only Step~1 uses the flat support. Let $\epsilon\le\epsilon_3$. In the argument of Lemma~\ref{lem:uniform}, $\epsilon_3\le\epsilon_1$ and $|a_M(x)|\epsilon_1^{2}+K_M\epsilon_1^{4}\le\frac12$ for all $x\in A$, so Theorem~\ref{thm:curved} gives $\frac12f(x)V_dr^{d}\le N(x,r)\le\frac32f(x)V_dr^{d}$ for $x\in A$ and $0<r\le\epsilon$. On $A$ the density is at least $f_0$ and, by Assumption~\ref{ass:sheet}, at most a constant $f_1$. The bounds of Step~1 therefore hold with $r_*=\epsilon$ and with $\frac32f_1$ in place of $M_0$. The identity $P\{W(x)>u\}=N(x,\epsilon e^{-u})$ holds because $F$ is continuous, as shown in the proof of Corollary~\ref{cor:curvedbias}. Steps 2 to 5 use only these bounds and the independence of the observations, with the integral in Step~3 taken with respect to the distribution of $X_j$. Hence Proposition~\ref{prop:lln} holds as well. Lemma~\ref{lem:weights} is algebraic. Theorem~\ref{thm:correction} uses Theorem~\ref{thm:avgbias} only through the form $D_A(\epsilon)=d+\bar\beta_A\epsilon^{2}+\bar\lambda(\epsilon)$ and Proposition~\ref{prop:lln} only through its conclusion, and Corollary~\ref{cor:scale} uses only distances between observations. Both therefore hold as stated.
\end{proof}

\section{Details of the simulations}
\label{app:simulations}

All computations were done in R, version 4.5.3. The R Markdown file that generates the data, runs the estimators and produces the tables and the figures of the paper is provided as supplementary material.

\subsection{Data}

A data set of intrinsic dimension $d$ in $\mathbb{R}^{p}$ is produced by generating $n$ points in $\mathbb{R}^{d}$, adding $p-d$ zero coordinates, and applying a random orthogonal transformation. The transformation is the orthogonal factor of the QR decomposition of a $p\times p$ matrix of independent standard Gaussian entries, and a new one is drawn for each data set. It leaves all distances unchanged.

\begin{itemize}
\item \emph{Gaussian.} Independent standard Gaussian coordinates in
$\mathbb{R}^{d}$.
\item \emph{Hypercube.} Independent coordinates, uniform on $[0,1]$.
\item \emph{Sphere.} A standard Gaussian vector in $\mathbb{R}^{d+1}$
divided by its length. No transformation is applied. 
\item \emph{Swiss roll} (Figure~\ref{fig:swiss}). The points $(t\cos t,\,h,\,t\sin t)$ with $t=\frac32\pi(1+2u)$ and $h=21v$, where $u$ and $v$ are independent and uniform on $[0,1]$. No transformation is applied.
\item \emph{Torus} (Section~\ref{sec:manifold}). The points $(\cos u,\sin u,\cos v,\sin v)$ with $u$ and $v$ independent and uniform on $[0,2\pi]$.
\end{itemize}

In the benchmark of Section~\ref{sec:numerical} the settings are numbered $s=1,\dots,10$ in the order in which they appear in the supplementary file, and the data sets of each setting $r=1,\dots,100$. Data set $r$ of setting $s$ is generated after setting the seed of the random number generator to $20261206+10000\,s+r$. Each data set can therefore be reproduced on its own, and the data do not depend on the order of computation or on the number of processor cores, of which six were used.

\subsection{Estimators}

\begin{itemize}
\item \emph{Corrected estimator.} The algorithm of Section~\ref{sec:correction}, with $k\in\{10,15,20,30,40,60\}$ and a minimum of three neighbours at the smallest radius.
\item \emph{Cabrera (1993).} One radius, the median over the points of the distance to the $20$th nearest neighbour. The local estimate $m/S$ is computed at the points with at least three neighbours, and the estimates are combined by a mean from which five per cent of the values are removed at each end.
\item \emph{Levina--Bickel.} The function \texttt{lbmle} of the package \texttt{ider} (version 0.1.1), without its bias correction option, averaged over $k=10,\dots,20$.
\item \emph{Pooled estimator.} The function \texttt{maxLikGlobalDimEst}
of the package \texttt{intrinsicDimension} (version 1.2.0) with $k=20$.
With a fixed number of neighbours the pooled estimator is the harmonic
mean of the local estimates.
\item \emph{MiND.} The function \texttt{dancoDimEst} of \texttt{intrinsicDimension} with $k=20$ and the upper limit of the search equal to the ambient dimension. In that package the option \texttt{MIND\_MLk} gives the integer-valued estimator and \texttt{MIND\_MLi} the continuous one. In low dimension the continuous version sometimes returns the integer value unchanged; we report what the package returns.
\item \emph{SIDE.} The function \texttt{side} of \texttt{ider}, with the methods \texttt{disc} (integer-valued) and \texttt{cont} (continuous), the local estimates combined by their average, and the upper limit of the search equal to the ambient dimension.
\item \emph{TLE.} Translated into R from the source code of the Python package scikit-dimension \citep{bac2021scikit}, with $20$ neighbours. The parts of that code that handle duplicated points are omitted, since the simulated data contain none. 

\item \emph{TwoNN.} The maximum-likelihood form of the estimator, $(n-1)/\sum_j\log(T_{2j}/T_{1j})$, where $T_{1j}$ and $T_{2j}$ are the distances from $X_j$ to its first and second nearest neighbours.
\item \emph{ABIDE.} Translated into R from the Python package DADApy, with the default settings of that code: a starting value from the two-nearest-neighbour estimator, a neighbourhood size chosen at each point by a likelihood-ratio test at level $10^{-6}$ with at most $100$ neighbours, and five iterations.
\item \emph{GeoMLE and fastGeoMLE.} Translated into R from the Python code published by the authors, with the default settings of that code: $k=10,\dots,40$, ten repetitions of $20$ bootstrap samples, regression on the neighbourhood radius and its square with weights equal to the reciprocal of the standard deviation, and a ridge penalty of $0.005$. The one difference is that the two estimators are computed from the same bootstrap samples, to save time.
\end{itemize}

For the Levina--Bickel, pooled and MiND estimators we also computed the estimates directly from their defining formulas on one data set, a Gaussian of dimension five, and the values agreed with those of the packages to four decimal places.

\subsection{The other tables}

Table~\ref{tab:gauss} is not a simulation. For the standard Gaussian density the probability of a ball is a non-central chi-squared probability, and $E(U)$ is obtained from it by numerical integration. Table~\ref{tab:averaging} uses $40$ data sets of size $1000$ for each dimension, at a radius equal to the median distance to the tenth nearest neighbour, and the comparison for the pooled estimator in Section~\ref{sec:averaging} uses $30$ data sets of size $2000$. Table~\ref{tab:example} is one data set of size $1000$. Table~\ref{tab:torus} uses $20$ data sets of size $2000$.

\subsection{The real data}

The images are the training set of the MNIST database, $60000$ images in all. Identical images within a subsample are removed, and the grey levels are divided by $255$. Subsample $r$ of digit $g$ is drawn after setting the seed to $20261206+1000\,g+10\,r$. Figure~\ref{fig:scale} uses one further sample of $2000$ images of each digit. On the images the estimators have the settings of the simulations.

\subsection{Timing}

The times in Figure~\ref{fig:timing} are elapsed times from the data matrix to the estimate on a single core, and each is the median of three data sets of the given size. For the fixed-radius estimator, the corrected estimator, TLE, TwoNN and ABIDE the time includes computing and sorting the matrix of distances. GeoMLE and fastGeoMLE are computed together and timed as one. The timings were obtained on an Apple MacBook Pro with an M2 Pro processor and 16 GB of memory, running macOS 15.4.1.

\end{document}